\documentclass[12pt]{article}%
\usepackage{amsfonts}
\usepackage{bm}
\usepackage{cite}
\usepackage{mathrsfs}
\usepackage{amsmath}
\usepackage{graphicx}
\usepackage{verbatim}
\usepackage{color}
\usepackage{enumerate}
\usepackage{amsfonts}
\usepackage[normalem]{ulem}
\usepackage{amssymb}
\usepackage{authblk}
\usepackage{float}
\usepackage[hang,flushmargin]{footmisc}
\usepackage{lipsum}
\usepackage[font=footnotesize]{caption}
\usepackage{empheq}
\usepackage{tikz-cd}
\usepackage{soul}
\usepackage{makecell}
\usepackage{longtable}
\usepackage{framed}
\usepackage{cancel}
\DeclareMathOperator{\sech}{sech}

\csname @addtoreset\endcsname{equation}{section}
\usepackage{color}
\usepackage[colorlinks=true,
            linkcolor=black,
            urlcolor=magenta,
            citecolor=blue]{hyperref}

 \newcommand{\badat}{\begin{alignedat}} 
 \newcommand{\eadat}{\end{alignedat}}

\usepackage{soul}

\definecolor{ForestGreen}{rgb}{0.13, 0.55, 0.13}
\definecolor{airforceblue}{rgb}{0.36, 0.54, 0.66}
\definecolor{orange}{rgb}{1.0, 0.5, 0.0}
\definecolor{amethyst}{rgb}{0.6, 0.4, 0.8}
\definecolor{awesome}{rgb}{1.0, 0.13, 0.32}
\definecolor{chromeyellow}{rgb}{1.0, 0.65, 0.0}
\definecolor{blue-violet}{rgb}{0.54, 0.17, 0.89}

\begin{document}

\title{\vspace{-70pt} \Large{{\sc 
Dilatation Symmetry and Hypergeometric Representations of Celestial Graviton Amplitudes}
}\vspace{10pt}}
\author[a]{\normalsize{Yoel Parra-Cisterna}}
\author[b]{\normalsize{Francisco Rojas}}

\vspace{30pt}

\affil[a]{{\small\textit{Facultad de F\'isica, Pontificia Universidad Cat\'olica de Chile, Santiago, Chile}}}
\affil[b]{{\small\textit{Facultad de Ingenier\'ia y Ciencias, Universidad Adolfo Ib\'a\~nez, Santiago, Chile}}}

\date{}
\maketitle

\begin{abstract}

Loebbert, Mojaza, and Plefka \cite{Loebbert:2018xce} identified a hidden conformal symmetry in tree-level graviton scattering amplitudes in arbitrary spacetime dimensions. Motivated by this observation, we investigate the celestial interpretation of the associated dilatation symmetry. Starting from a cubic-graph decomposition, we derive a general Mellin–Barnes representation of tree-level $n$-graviton amplitudes in which the dependence on the external energies is explicitly factorized, making their homogeneity manifest. The momentum-space dilatation condition translates into a distributional constraint on the sum of celestial conformal dimensions. Within this framework, we obtain a multivariate hypergeometric representation of celestial graviton amplitudes and investigate its simplifications in four dimensions, particularly in the maximally helicity-violating sector. We further examine the compatibility of this scaling structure with the leading soft graviton theorem and discuss connections to AdS contact Witten diagrams and Liouville correlators.

\end{abstract}

\newpage
\begin{small}
{\addtolength{\parskip}{-2pt}
 \tableofcontents}
\end{small}
\thispagestyle{empty}
\newpage

\section{Introduction}

Scattering amplitudes often exhibit symmetries and analytic structures that are not manifest at the level of the underlying Lagrangian. Since scattering amplitudes describe transitions between asymptotic states, they inherit Poincaré invariance, with translations encoded in momentum conservation and Lorentz transformations acting on the external momenta and polarization data.  Additional symmetries may nevertheless emerge on shell.  A familiar example is four-dimensional Yang-Mills theory, whose tree-level amplitudes inherit the conformal symmetry of the classical theory and admit a direct realization of the conformal generators in both the spinor-helicity basis \cite{Witten:2003nn} and the momentum basis \cite{Loebbert:2018xce}.

Gravity provides another interesting setting for investigating symmetries of scattering amplitudes, particularly in view of its rich asymptotic structure. A prominent example is the Bondi–van der Burg–Metzner–Sachs (BMS) group, which arises from the asymptotic structure of flat spacetime and whose associated Ward identities are closely related to soft graviton theorems and infrared physics \cite{Bondi:1962px,Sachs:1962wk,Strominger:2013jfa}. This illustrates how the asymptotic structure of gravity reveals additional symmetries with direct implications for scattering observables, motivating a broader investigation of the symmetry properties of gravitational amplitudes.

Beyond these asymptotic symmetries, Loebbert, Mojaza and Plefka identified a distinct conformal structure in tree-level graviton scattering amplitudes in arbitrary spacetime dimensions, despite the absence of conformal invariance in the Einstein–Hilbert action \cite{Loebbert:2018xce}. In their formulation, the complete amplitudes, including the momentum-conserving Dirac delta function, satisfy conformal Ward identities under suitable momentum-space conformal generators. In particular, invariance under dilatations requires the conformal weights associated with the external states to satisfy
\begin{equation}
\sum_{i=1}^{n}\widehat{\Delta}_i=d-2.
\end{equation}
For equal conformal dimensions, this gives $\widehat{\Delta}=(d-2)/n$, so that the dimension assigned to each graviton depends explicitly on the particle multiplicity. The differential identities underlying the special conformal invariance conjectured in \cite{Loebbert:2018xce} were subsequently reformulated and proved for arbitrary multiplicity by Nützi and Reiterer \cite{Nutzi:2019ufl} in terms of second-order differential operators acting on dimension-independent kinematic variables. Their realization as conformal Ward identities in a fixed spacetime dimension, however, remains an open question.

Since celestial amplitudes make the Lorentz SL(2,$\mathbb{C})$ conformal structure manifest, they provide a natural framework in which to investigate the scaling properties underlying this observation. Amplitudes in this basis are obtained by Mellin transforming momentum-space scattering amplitudes with respect to the external energies, thereby replacing momentum eigenstates with boost eigenstates labeled by celestial conformal dimensions $\Delta_i$ \cite{Strominger:2017zoo, Pasterski:2016qvg, Pasterski:2017kqt, Pasterski:2017ylz}. Since the Mellin transform probes the full range of external energies, amplitudes exhibiting power-law scaling generally require a distributional interpretation. In this setting, we show that momentum-space dilatation symmetry admits a direct celestial interpretation through a constraint on the distributional support of the Mellin-transformed amplitude. Using the universal homogeneity of tree-level graviton amplitudes and separating the overall energy scale from the relative energy fractions, we find that, upon choosing
\begin{equation}
\sum_{i=1}^{n}\mathrm{Re}\Delta_i=d-2.
\end{equation}
the Mellin transform over the overall energy scale yields a delta distribution enforcing
\begin{equation} 
\sum_{i=1}^{n}\operatorname{Im}\Delta_i=0.
\end{equation}
The condition on the total real celestial scaling dimension coincides with the total conformal weight required by momentum-space dilatation invariance in \cite{Loebbert:2018xce}. This correspondence follows from the common scaling properties of gravitational amplitudes and does not require identifying the individual celestial dimensions $\Delta_i$ with the momentum-space weights $\widehat{\Delta}_i$.

To investigate this connection systematically, we develop a general representation of tree-level graviton scattering amplitudes in arbitrary spacetime dimensions. Starting from a cubic-graph decomposition and introducing Mellin–Barnes representations for the propagators, we explicitly factorize the dependence on the external energies into monomial powers. This construction makes the homogeneity of gravitational amplitudes manifest at the level of individual graph contributions and provides a systematic starting point for the celestial Mellin transform. Within this framework, we obtain a multivariate hypergeometric representation of celestial graviton amplitudes. In four dimensions, the maximally helicity-violating (MHV) sector admits further simplifications, leading to connections with AdS contact Witten diagrams and, upon analytic continuation to Klein space, with Liouville correlators. We also examine the compatibility of this scaling structure with the leading soft graviton theorem.

\section{Graviton amplitudes in the momentum basis}\label{Scattering amplitudes of gravitons in momentum basis}

The computation of graviton scattering amplitudes in arbitrary spacetime dimensions is notoriously difficult when approached directly through conventional Feynman diagrams, due to the large number of interaction vertices and the rapid growth in the number of contributing diagrams as the multiplicity increases. Over the years, several on-shell techniques have been developed to overcome these difficulties, including recursion relations \cite{
Bedford:2005yy, Benincasa:2007qj, Arkani-Hamed:2008bsc} and alternative representations that make the underlying structure of the amplitudes more transparent (for instance, the Cachazo-He-Yuan formula  \cite{Cachazo:2013hca, Cachazo:2013iea}). In this section, we review some general concepts of tree-level graviton amplitudes in momentum space. Due to the inherent difficulty of working with explicit amplitudes, we will use the cubic-graph decomposition of the amplitude to determine the dependence on the external energies. This will be useful for our later purposes.

The scattering amplitude of $n$ gravitons in perturbative Einstein gravity can be written as
\begin{eqnarray}
    \mathcal{M}_{n}(k_{1}, \dots , k_{n})&=&\left( \frac{\kappa_d}{2}\right)^{n-2}\delta^{(d)}(P)M_{n}(k_{1}, \dots, k_{n}),
\end{eqnarray}
where the $\delta-$function implements momentum conservation, $\delta^{(d)}(P)\equiv \delta^{(d)}\left( \sum_{i=1}^{n}k_{i}^{\mu}\right)$, with $k^{\mu}_i$ the momentum of the $i^{\textrm{th}}$ graviton and $\kappa_d$ the $d-$dimensional gravitational coupling. The object $M_{n}$ is the $\delta-$stripped amplitude, namely the part of the amplitude that contains the non-trivial dependence on the external kinematics and polarizations. Since we are interested in external gravitons, every external particle is massless. Therefore, each external momentum satisfies the on-shell condition, $k_i^2=0$. The corresponding polarization tensor will be denoted by $\epsilon_{i}^{\mu \nu}.$ For physical graviton states, this tensor is symmetric, transverse and traceless\footnote{Here, we use the mostly-plus convention for the metric, $(-, +, +, +)$.} 
\begin{eqnarray}\label{polarization tensor prop}
    \epsilon_{i}^{\mu \nu}=\epsilon_{i}^{\nu \mu},\qquad k_{i\,\mu}\epsilon_{i}^{\mu \nu}=0,\qquad \eta_{\mu \nu}\epsilon_{i}^{\mu \nu}=0.
\end{eqnarray}
For helicity eigenstates, it is often useful to write the graviton polarization tensor as the product of two polarization vectors, $\epsilon_{i}^{\mu \nu}=\epsilon^{\mu}_i \epsilon^{\nu}_i$. The conditions \eqref{polarization tensor prop}  then translate into
\begin{eqnarray}\label{polarization vector prop}
    k_{i}\cdot\epsilon_{i}=0,\qquad \epsilon_{i}\cdot \epsilon_i=0.
\end{eqnarray}
There is also a gauge redundancy associated with the transformation of the polarization vector, given by $\epsilon_{i}^{\mu}\to \epsilon_{i}^{\mu}+k_{i}^{\mu}$, which follows from diffeomorphism invariance of the linearized theory.

A crucial difference between gluons and gravitons is the absence of color in gravity. While Yang-Mills amplitudes admit a color decomposition into partial amplitudes with cyclic and reversal symmetries, graviton amplitudes have no preferred ordering and are fully symmetric under permutations of the external data, $\mathcal{M}_n(1,\dots,n)
=
\mathcal{M}_n\bigl(\mathcal{P}_n(1,\dots,n)\bigr),
$ with the permutation acting on the momenta, helicities, and polarizations. This reflects the bosonic nature of gravitons. This motivates the introduction of a permutation operator
\begin{eqnarray}\label{permutation gravitones}
    \mathcal{P}_n\left[M_n\right](1, \ldots, n)=\frac{1}{n!} \sum_{\pi\in S_n} M_n(\pi(1), \ldots, \pi(n)),
\end{eqnarray}
where $S_n$ is the symmetric group on $n$ elements. This operation makes explicit the fact that the physical amplitude is a permutation-invariant object.

Let us now discuss the scaling behavior of graviton amplitudes. This property is important because it controls the action of the dilatation operator in the momentum basis and will serve as one of the cornerstones of this work. The result follows from a simple counting argument developed in Appendix \ref{Degree of Homogeneity}, which establishes that the tree-level $\delta-$stripped amplitude is a homogeneous function of degree two in the momenta. Combined with the scaling property of the delta function, $\delta^{(d)}(\rho P)=\rho^{-d}\delta^{(d)}( P)$, this implies that the full amplitude satisfies
\begin{eqnarray}\label{complete homo graviton}
    \mathcal{M}_{n}(\rho k_{1},\cdots, \rho k_{n})=\rho^{2-d}\mathcal{M}_n(k_{1},\cdots, k_{n}).
\end{eqnarray}
This universality is special to gravity and differs from the gluon case, where the degree of homogeneity depends on the number of external particles.

As discussed earlier, explicit expressions for graviton scattering amplitudes can become increasingly lengthy and complicated as the number of external particles grows. Nevertheless, their general structure can be organized in a compact and systematic form. Although the following construction applies to general tree-level scattering amplitudes involving massless particles, we will restrict our attention to graviton scattering. To this end, we employ the cubic-tree decomposition of graviton amplitudes (see, for instance, \cite{Carrasco:2015iwa}), in which higher-point contact interactions are absorbed into suitable kinematic numerators, allowing the full amplitude to be expressed as a sum over cubic tree diagrams. This representation provides a convenient starting point for explicitly factorizing the dependence on the external energies and making the homogeneity of individual cubic contributions manifest. For illustrative purposes, the four-graviton case is worked out in detail in Appendix \ref{WeinbergAppendix}.

We now extend this discussion to the general case, where an $n$-point tree-level graviton amplitude can be expressed as a sum over cubic tree graphs, as
\begin{equation}\label{cubic decomposition}
    M_n=\sum_{g\in\Gamma^{(3)}_n}\frac{N_{n, g}}{\prod_{e\in g} P^2_{L_e}},
\end{equation}
where $\Gamma^{(3)}_n$ denotes the set of all distinct cubic tree-level decompositions of an $n$-point amplitude, $e$ runs over the $(n-3)$ internal propagators of each cubic graph\footnote{See \eqref{legs number}. For a three-graviton vertex, it follows that $3V_3=2I+n.$ Together with \eqref{euler th disk}, this implies $I=n-3$.}, and $P_{L_e}$ is the momentum flowing through the corresponding internal propagator. Here, $L_e\equiv L^{(g)}_e$ denotes the subset of external legs lying on one side of the internal propagator $e$ of a given graph $g$,
\begin{equation}\label{propagators}
    P_{L_e}^{\mu}=\sum_{i\in L_e}k_i^{\mu}.
\end{equation}
An illustrative example for the five-graviton case is provided in \eqref{Gamma 5} and discussed below. For $n$ external gravitons, there are $|\Gamma_n^{(3)}|=(2n-5)!!$ distinct cubic tree graphs. The quantities $N_{n, g}$ are pole-free kinematic numerators depending on the external momenta and polarization tensors. Contributions from higher-point contact interactions can be absorbed into these numerators, so that the full tree-level amplitude can be represented entirely in terms of cubic graphs.  This decomposition is not unique; consequently, the factors $N_{n, g}$ are also not uniquely defined. Indeed, under the shift $N_{n, g}\rightarrow N_{n, g} + R_g$, with $\sum_{g\in\Gamma^{(3)}_n}\frac{R_g}{\prod_{e\in g} P^2_{L_e}}=0$, the full amplitude $M_n$ remains unchanged. This freedom is known as generalized gauge symmetry \cite{Bern:2010ue}.

The gravitational numerators $N_{n, g}$ may also be constructed from gauge-theory kinematic numerators through color-kinematics duality and the double-copy prescription \cite{Bern:2008qj, Bern:2010ue}. In a BCJ representation \cite{Bern:2008qj}, a gauge-theory amplitude is written in terms of cubic graphs with color factors $c_g$ and kinematic numerators $n_{n, g}$, chosen such that the latter satisfy the same Jacobi relations as the color factors. Replacing the color factors by a second set of kinematic numerators, $c_g\rightarrow \tilde n_{n, g}$, yields the corresponding gravitational amplitude, for which the gravitational numerator takes the form $N_{n, g}=n_{n, g}\tilde n_{n, g}$. In what follows, we will not rely on these correspondences in our general construction in arbitrary spacetime dimensions. Instead, our analysis will rely entirely on the intrinsic properties of graviton amplitudes and their cubic representation.

By homogeneity in the momenta, the product of propagators satisfies
\begin{equation}
    \textrm{deg}\left(\prod_{e\in g}P^2_{L_e} \right)=2(n-3).
\end{equation}
Since the stripped amplitude \eqref{cubic decomposition} has degree $2$, it follows that
\begin{equation}\label{homogeneity Ng}
     \textrm{deg}(N_{n, g})=2n-4.
\end{equation}
In what follows, we choose a cubic representation in which each kinematic numerator is homogeneous of degree $2n-4$ in the external momenta. The explicit form of $N_{n, g}$ depends on the particular cubic graph $g$; nevertheless, its general kinematic structure can be determined from Lorentz invariance and dimensional analysis,
\begin{equation}\label{Ng Lorentz}
     N_{n, g}=\sum_{\alpha}C_{g, \alpha}\prod_{i<j}(k_i\cdot k_j)^{m_{ij}^{(\alpha)}}\prod_{i\neq j}(k_i\cdot \epsilon_j)^{u_{ij}^{(\alpha)}} \prod_{i<j}(\epsilon_i\cdot \epsilon_j)^{v_{ij}^{(\alpha)}}.
\end{equation}
Here, $\alpha$ labels the different Lorentz-invariant monomial structures contributing to $N_{n, g}$, with $m_{ij}^{(\alpha)}, u_{ij}^{(\alpha)}, v_{ij}^{(\alpha)}\geq 0$ specifying the corresponding powers of each kinematic contraction. The exponents are constrained by the momentum homogeneity and polarization degree of the gravitational numerator, \eqref{homogeneity Ng}, such that
\begin{equation}
    2 \sum_{i<j} m_{i j}^{(\alpha)}+\sum_{i \neq j} u_{i j}^{(\alpha)}=2 n-4.
\end{equation}
To make the resulting energy dependence of the amplitude explicit, we now use the momentum parametrization $ k^{\mu}_{i}=\eta_{i}\omega_{i} q^{\mu}_{i}(\vec{z}_i)$, with $\eta_i=\pm1$ distinguishing outgoing and incoming particles, respectively, $\omega_i$ the energy of the $i-$th graviton and
\begin{equation}\label{momentumparametrizationD}
    q_{i}^{\mu}(\vec{z})=\frac{1}{2}\left( 1+|\vec{z}_{i}|^{2},\;2\vec{z}_{i},\;1-|\vec{z}_{i}|^{2}\right)\,,\qquad q_{i}^2=0,
\end{equation}
where $\vec{z}_{i}$ are points on the $(d-2)$-dimensional celestial sphere. The Lorentz-invariant kinematic products (in the sense given by \eqref{Lorentz invariance}) factorize into powers of the external energies and functions of the null directions and polarization data
\begin{equation}
    \begin{aligned}
        k_{i}\cdot k_{j}=& \eta_{i}\eta_j \omega_i \omega_j (q_i\cdot q_j),\\
         k_{i}\cdot \epsilon_{j}=&\eta_i \omega_i (q_i\cdot \epsilon_j).
    \end{aligned}
\end{equation}
Here, the polarization vectors can be parametrized in terms of derivatives of the null vector $q^\mu$ with respect to the coordinates on the celestial sphere. Then, without loss of generality, we can rewrite \eqref{Ng Lorentz} as
\begin{equation}\label{N kinematic factor }
    N_{n, g}=\sum_{\alpha}D_{g, \alpha}(q, \epsilon)\prod_{i=1}^n\omega_i^{p_i^{(\alpha)}},  
\end{equation}
with $\sum_{i=1}^{n}p_i^{(\alpha)}=2n-4$ fixed by momentum homogeneity. The explicit form of each individual energy exponent $p_i^{(\alpha)}$ cannot be determined without analyzing the contributing kinematic structures case by case. Similarly, the coefficients $D_{g,\alpha}$ also depend on the particular representation chosen for the amplitude. Nevertheless, as discussed in Section \ref{WeinbergAppendix}, some of these coefficients can be related to the kinematic numerators $N_{n-1,g'}$ of the amplitude with one fewer graviton, within the framework of Weinberg's leading soft graviton theorem.

On the other hand, in \eqref{cubic decomposition} we must also account for the product of propagators appearing in the denominator. For a given propagator $e$, using the null-momentum parametrization, it follows from \eqref{propagators} that
\begin{equation}\label{Propagator Zomega}
    P_{L_e}^2=\sum_{\substack{i<j\\ i,j\in L_e}}Z_{ij}\omega_i \omega_j =\sum_{a=1}^{N_L}Z_{i_{a} j_{a}}\omega_{i_a} \omega_{j_a},
\end{equation}
where we have defined the energy-independent variable $Z_{ij}\equiv 2\eta_i \eta_j (q_i\cdot q_j)$. In the second step, the index $a$ runs over the unordered pairs of elements of $L_e$, with 
\begin{equation}
    N_L\equiv \binom{|L_e|}{2}=\frac{|L_e|(|L_e|-1)}{2}.
\end{equation}
The relabeling in \eqref{Propagator Zomega} is introduced for convenience, as it allows the individual terms in the propagator denominator to be directly identified with the variables entering the Mellin–Barnes representation, as shown below. For instance, let $L_e=\{1, 2, 3\}$. Then, the set of its unordered pairs is $\{(i_1 j_1), (i_2 j_2), (i_3 j_3)\}=\{(1, 2), (1, 3), (2, 3)\}$.

The Mellin–Barnes representation provides a convenient way to rewrite inverse sums as complex  contour integrals over products of monomials. This representation allows us to separate the different kinematic contributions appearing in the propagator denominator \eqref{cubic decomposition}. The Mellin–Barnes representation reads \cite{Dubovyk:2022obc}
\begin{equation}
   \begin{aligned}
       \frac{1}{(X_1 +\cdots + X_{N})^{\rho}}&=\frac{1}{(2\pi i)^{N-1}}\frac{1}{\Gamma(\rho)}\int_{c*-i\infty}^{c*+i\infty} \prod_{i=1}^{N-1}d\nu_i \left(\prod_{j=1}^{N-1}\Gamma(-\nu_j)X_j^{\nu_j} \right) X_N^{-\rho-\sum_{k=1}^{N-1}\nu_k}\\
    &\quad\times\Gamma\left( \rho+\sum_{k=1}^{N-1}\nu_k\right),
   \end{aligned} 
\end{equation}
where $c*\in\mathbb{R}$ specifies the vertical contour of integration separating the poles of $\Gamma(-\nu_j)$ from those of $\Gamma\left( \rho+\sum_{k=1}^{N-1}\nu_k\right)$, thereby ensuring convergence. The Mellin–Barnes representation is initially valid in a domain where the arguments and integration contours satisfy the corresponding convergence conditions. Complex powers are defined using the principal branch of the logarithm. For physical kinematics, the propagator denominators are understood with the Feynman $i0^+$ prescription, which specifies the appropriate boundary values and branch choices. Although this prescription is essential for a precise definition of the physical amplitudes, we will not explicitly keep track of the $i0^+$ regulator in the following. Applying this representation to the propagator in Eq. \eqref{Propagator Zomega}, with $\rho=1$,  
 we obtain
\begin{equation}\label{casi propag omegas}
    \begin{aligned}
        \frac{1}{P^2_{L_e}}=&\frac{1}{(2\pi i)^{N_L-1}}\int_{c*-i\infty}^{c*+i\infty} \prod_{i=1}^{N_L-1}d\nu_{i}^{(e)} \prod_{j=1}^{N_L-1}\Gamma\left(-\nu_{j}^{(e)}\right)\,\Gamma\left( 1+\sum_{k=1}^{N_L-1}\nu_{k}^{(e)}\right)\\
        &\times  \left(\prod_{a=1}^{N_L-1}(Z_{i_a j_a})^{\nu_a^{(e)}}\right)(Z_{i_{N_L} j_{N_L}})^{-1-\sum_{k=1}^{N_L-1}\nu_k^{(e)}} \left(\prod_{a=1}^{N_L-1}(\omega_{i_a} \omega_{j_a})^{\nu_a^{(e)}}\right)(\omega_{i_{N_L}} \omega_{j_{N_L}})^{-1-\sum_{k=1}^{N_L-1}\nu_k^{(e)}}.
    \end{aligned}  
\end{equation}
Here, each propagator $e$ is associated with its own set of independent Mellin–Barnes variables,
$\bm{\nu}_e=\left(\nu_1^{(e)}, \ldots, \nu_{N_L-1}^{(e)}\right)$. We now collect the entire dependence on the external energies into a single product. Consider the product $\prod_{a=1}^{N_L-1}(\omega_{i_a} \omega_{j_a})^{\nu_a^{(e)}}$. For a fixed $r\in L_e$, the $a$-th factor contributes to the exponent of $\omega_r$ whenever $r=i_a$ or $r=j_a$. Hence, the contribution of the $a$-th factor to the exponent of $\omega_r$ can be written as $\nu_a^{(e)}(\delta_{i_a r}+\delta_{j_a r})$. Then, the complete product reads
\begin{equation}
      \left(\prod_{a=1}^{N_L-1}(\omega_{i_a} \omega_{j_a})^{\nu_a^{(e)}}\right)(\omega_{i_{N_L}} \omega_{j_{N_L}})^{-1-\sum_{k=1}^{N_L-1}\nu_k^{(e)}}=\prod_{r\in L_e}\omega_r^{\beta^{(e)}_r(\bm{\nu}_e)},
\end{equation}
where the energy exponents are given by
\begin{equation}
   \beta_r^{(e)}(\bm{\nu}_e)= \sum_{a=1}^{N_L-1} \nu_{a}^{(e)}(\delta_{r i_a}+\delta_{r j_a})-\left(1+\sum_{a=1}^{N_L-1}\nu_a^{(e)}\right)(\delta_{r i_{N_L} }+\delta_{r j_{N_L}}).
\end{equation}
From its definition, it follows directly that $\sum_{r\in L_e}\beta_r^{(e)}=-2$, reflecting the overall degree $2$ in the external energies of the propagator. Using the previous results, Eq. \eqref{casi propag omegas} can be written compactly as
\begin{equation}\label{fact propagator}
    \frac{1}{P^2_{L_e}}\equiv \int\,[d\bm{\nu}_e]\,Z_e(\bm{\nu}_e)\prod_{r\in L_e}\omega_r^{\beta^{(e)}_r(\bm{\nu}_e)},
\end{equation}
where, for notational convenience, we have defined the Mellin–Barnes measure
\begin{equation}
      [d\bm{\nu}_e]= \frac{\Gamma\left( 1+\sum_{k=1}^{N_L-1}\nu_k^{(e)}\right) }{(2\pi i)^{N_L-1}}\prod_{i=1}^{N_L-1}d\nu_i^{(e)} \,\Gamma\left(-\nu_i^{(e)}\right),
\end{equation}
together with the kinematic factor
\begin{equation}
    Z_e(\bm{\nu}_e)=\left(\prod_{a=1}^{N_L-1}(Z_{i_a j_a})^{\nu_a^{(e)}}\right)(Z_{i_{N_L} j_{N_L}})^{-1-\sum_{k=1}^{N_L-1}\nu_k^{(e)}}.
\end{equation}
With these new expressions for the propagator \eqref{fact propagator} and the kinematic factor \eqref{N kinematic factor }, the cubic decomposition in Eq. \eqref{cubic decomposition}  can be rewritten so that the dependence on the external energies is explicitly separated from the remaining kinematic data, yielding
\begin{equation}\label{factorized M graviton}
    M_n=\sum_{g\in\Gamma^{(3)}_n}\left[\sum_{\alpha}D_{g, \alpha}(q, \epsilon) \int_{\mathcal{C}_g} \left(\prod_{e\in g}[d\bm{\nu}_e]\,Z_e(\bm{\nu}_e)\right)\prod_{i=1}^{n}\omega_i^{\theta^{( \alpha)}_i(\bm{\nu})}\right],
\end{equation}
where $\bm{\nu}=\{\bm{\nu}_e\}_{e\in g}$, and $\mathcal{C}_g$ denotes the product of the independent Mellin–Barnes integration contours associated with the propagators of the cubic graph $g$, as specified in Eq. \eqref{casi propag omegas}. Thus, the dependence on the external energies is entirely encoded in the exponents $\theta_i^{(\alpha)}(\bm{\nu})$, while $D_{g,\alpha}(q,\epsilon)$ and $Z_e(\bm{\nu}_e)$ contain the remaining kinematic dependence. The exponent $\theta_i^{(\alpha)}(\bm{\nu})$ is obtained by combining the energy dependence coming from the kinematic factor $N_{n, g}$ with that arising from the product of propagators. For a fixed external leg $i$, the numerator contributes the power $p_i^{(\alpha)}$, whereas each propagator contributes an additional term $\beta_i^{(e)}(\bm{\nu}_e)$ only when the leg $i$ belongs to the corresponding set $L_e$. Hence, the total power of $\omega_i$ is given by the sum of the numerator contribution and all propagator contributions associated with that leg,
\begin{equation}
    \left(\prod_{i=1}^{n}\omega_i^{p_i^{(\alpha)}}\right)\prod_{e=1}^{n-3}\prod_{r\in L_e}\omega_r^{\beta_r^{(e)} (\bm{\nu}_e)}= \prod_{i=1}^{n}\omega_i^{\theta^{( \alpha)}_i(\bm{\nu})},
\end{equation}
with
\begin{equation}
    \theta^{( \alpha)}_i(\bm{\nu})=p_i^{(\alpha)}+\sum_{e=1}^{n-3}\sum_{r\in L_e}\delta_{i r}\beta_r^{(e)}(\bm{\nu}_e).
\end{equation}
which satisfies $\sum_{i=1}^n  \theta^{( \alpha)}_i(\bm{\nu})=2$. These quantities depend implicitly on the particular cubic graph $g$ under consideration, although this dependence will be left implicit in the notation for simplicity.

Equation \eqref{factorized M graviton} provides a general Mellin–Barnes representation of tree-level graviton scattering amplitudes in which the dependence on all external energies is explicitly factorized into monomial powers. Although the individual building blocks depend on the chosen cubic representation, their energy exponents satisfy a universal homogeneity relation, independently of the graph, numerator contribution, and Mellin–Barnes variables. This representation makes the scaling properties of gravitational amplitudes manifest and provides a systematic starting point for their transformation to the celestial basis. Its main advantage is therefore structural rather than computational: it organizes the energy dependence of arbitrary tree-level graviton amplitudes without requiring an explicit closed-form expression for the full amplitude.

This situation becomes simpler in four dimensions, where the additional simplifications associated with helicity and spinor-helicity variables allow the energy dependence to be determined more explicitly.

\subsection{Special case: four dimensions}

Wigner's classification of relativistic particles naturally introduces the notion of the little group \cite{Wigner:405887}, defined as the subgroup of the Lorentz group that leaves a reference momentum invariant. For massless particles in $d$ spacetime dimensions, the little group is $ISO(d-2)\simeq \mathbb{R}^{d-2}\rtimes SO(d-2)$. For ordinary finite-spin representations, the translational part acts trivially, so the physical polarization states transform under $SO(d-2)$. The four-dimensional case is special because $SO(2)\simeq U(1)$ is Abelian, and its irreducible representations are one-dimensional. Consequently, massless particles in four dimensions can be labeled by a single quantum number, the helicity.

The helicity description further allows four-dimensional scattering amplitudes to be organized into distinct helicity sectors. Of particular importance are the maximally helicity-violating (MHV) amplitudes, characterized by two negative-helicity particles and all remaining particles carrying positive helicity, or vice versa. To exploit these simplifications, we employ the spinor-helicity formalism, in which Lorentz-invariant contractions of two-component spinors, known as spinor-helicity brackets, provide a convenient way to express scattering amplitudes.

In the four-dimensional case, where the sphere is two-dimensional, it is convenient to define complex coordinates $z_i$ and $\bar z_i$, such that the transverse vector $\vec{z}_i$ appearing in Eq. \eqref{momentumparametrizationD} can be expressed as $\vec{z}_{i}=\tfrac{1}{2}(z_i+\bar{z}_i, i\left(\bar{z}_i-z_i\right))$. This parametrization allows us to express the spinor-helicity brackets directly in terms of the celestial coordinates and external energies,
\begin{equation}\label{spinorhelicity celestial}
    \langle i j\rangle=\sqrt{\omega_{i}\omega_{j}}z_{i j}\,,\hspace{2cm}[i j]=-\sqrt{\omega_{i}\omega_{j}}\bar{z}_{i j},
\end{equation}
where $z_{ij}:= z_i-z_j$ and similarly for $\bar{z}_{ij}$. These brackets provide a convenient representation of the Lorentz-invariant products of external momenta. For massless particles, the Mandelstam invariants are defined as
\begin{equation}\label{Mandelstam}
    s_{i j} =-\left(k_i+k_j\right)^2=-2 k_i \cdot k_j.
\end{equation}
In terms of the spinor-helicity brackets, they take the form
\begin{equation}\label{Mandelstamspinor}
   s_{i j}=-\eta_i \eta_j\langle i j\rangle[i j]=\eta_{i}\eta_{j}\omega_{i}\omega_{j}|z_{ij}|^2.
\end{equation}
A well-known example that fully exploits the simplifications of the spinor-helicity formalism is the tree-level MHV $n$-gluon amplitude, given by the Parke–Taylor formula \cite{Parke:1986gb}
\begin{eqnarray}\label{Parke–Taylor}
    A^{\textrm{YM}}_{n}(1^{-} 2^{-} 3^{+}\cdots n^{+})&=&\frac{\langle 12\rangle ^4}{\langle 1 2\rangle \langle 2 3\rangle\cdots \langle n 1\rangle},\notag\\
    &=&\frac{z_{12}^3}{z_{23}z_{34}\cdots z_{n1}}\frac{\omega_{1}\omega_{2}}{\omega_{3}\omega_{4}\cdots \omega_{n} }.
\end{eqnarray}
For $n\geq 4$,  the stripped MHV n-graviton amplitude in momentum space can be expressed as a permutation sum of the squares of color-ordered Yang-Mills MHV amplitudes, derived from recursion relations by Elvang and Freedman \cite{Elvang:2007sg},
\begin{eqnarray}\label{MHV Graviton 1}
    M_{n}(1^- 2^- 3^+\cdots n^+)=s_{1 n}\left( \prod_{j=4}^{n-1}\beta_{j}\right)[A_{n}^{\textrm{YM}}(1^- 2^- 3^+\cdots n^+)]^2+\mathcal{P}(34\cdots n),
\end{eqnarray}
where the symbol $\mathcal{P}(34\cdots n)$ denotes a sum over all permutations of the positive-helicity gravitons, $A_{n}^{\textrm{YM}}$ is the Parke–Taylor amplitude \eqref{Parke–Taylor}, $s_{ij}$ are the Mandelstam variables \eqref{Mandelstamspinor} and 
\begin{eqnarray}\label{beta factor}
    \begin{aligned}
         \beta_{j}&=-\frac{\langle  j\,j+1\rangle}{\langle 2  \,j+1\rangle }\sum_{r=3}^{j-1}\langle 2|r|j],\\
         &=\omega_{j}\frac{z_{j \,j+1}}{z_{2\, j+1} }\sum_{r=3}^{j-1}\eta_{r}\omega_{r}z_{2\, r}\bar{z}_{r j},
    \end{aligned}
\end{eqnarray}
where, in the second step, we used the spinor-helicity property $\langle i| l | j ]=\eta_l\langle i l\rangle \left[ l j\right]$, together with the massless parametrization \eqref{spinorhelicity celestial}. As shown in Appendix \ref{Power counting in MHV celestial graviton amplitude}, the product of the $\beta_j$ factors can be written in a form in which the dependence on the external energies is factorized, with each energy $\omega_i$ appearing with a definite exponent \eqref{prodB3}, such that 
\begin{eqnarray}
          \prod_{j=4}^{n-1}\beta_{j}=\sum_{r_4=3}^{3}\cdots \sum_{r_{n-1}=3}^{n-2} \left(\prod_{k=4}^{n-1} C_{k r_{k}}\right)\left(\prod_{j=3}^{n-1}\omega_{j}^{p_{j}(R)}\right),
\end{eqnarray}
where \eqref{p(R)}
\begin{equation}
    p_{j}(R)=\sum_{k=4}^{n-1}\left(\delta_{k j }+\delta_{r_k j}\right),
\end{equation}
and the coefficients $ C_{k r_{k}}$ are defined in \eqref{C coeff}.  Then, the MHV graviton amplitudes \eqref{MHV Graviton 1} can be written conveniently as
\begin{equation}\label{MHV Graviton 2}
    M_{n}(1^- 2^- 3^+\cdots n^+)=  Z_n^{(12\cdots n)}\left[\sum_{R}\left(\prod_{k=4}^{n-1} C_{k r_{k}}\right)\left(\prod_{j=1}^{n}\omega_{j}^{\theta_j(R)}\right)\right]+\mathcal{P}(34\cdots n),
\end{equation}
where the energy exponents $\theta_j(R)$ are defined by
\begin{equation}
    \begin{aligned}
         \theta_1=-\ell_1+1,&\qquad \theta_2=-\ell_2,\\
      \theta_k(R)=-\ell_k+p_k(R),\quad (\textrm{for}\;k=3,\cdots, (n-1)), &\qquad \theta_{n}=-\ell_n+1.
    \end{aligned}
\end{equation}
Here, $\ell_i$ are the helicities of the external gravitons, $-2$ for $i=1,2$, and $+2$ for $i=3, 4, \cdots, n$, whose presence follows directly from the squared Parke–Taylor formula \eqref{Parke–Taylor}. For notational convenience, we have defined
\begin{equation}
    Z_n^{(12\cdots n)}=\eta_{1}\eta_n\left(\frac{z_{12}^3|z_{1n}| }{z_{2 3}z_{3 4}\cdots z_{n 1}}\right)^2,
\end{equation}
and 
\begin{equation}
    \sum_{R}\equiv\sum_{r_4=3}^{3}\cdots \sum_{r_{n-1}=3}^{n-2}. 
\end{equation}
It is worth comparing \eqref{MHV Graviton 2} with \eqref{factorized M graviton}, which makes explicit how the MHV structure significantly simplifies the general form of the amplitude.

\section{Hidden conformal symmetry of tree-level graviton amplitudes}

In this section, the realization of conformal symmetry directly in the momentum basis will be reviewed for tree-level graviton amplitudes \cite{Loebbert:2018xce}. The main goal is to show how conformal generators act on complete amplitudes, where the momentum-conserving Dirac delta function is kept explicitly. This point is important because dilatations and special conformal transformations do not commute with the delta function. Therefore, the Ward-like identities receive two contributions: one from the action of the generators on the stripped amplitude and the other from the $\delta-$function.

Let $G_{i, \widehat{\Delta}}=\{P_{i}, J_{i}, D_{i, \widehat{\Delta}}, K_{i, \widehat{\Delta}} \}$ denote the generators of the $d$-dimensional conformal algebra in the momentum basis, i.e., after performing the Fourier transformation. When acting on the $i^{\textrm{th}}$ leg, they take the form\footnote{Here, we are using the following notation for the derivatives
\begin{eqnarray}
    \partial_{X_{i}, \mu}:=\frac{\partial}{\partial X_{i}^{\mu}}\,.
\end{eqnarray}}
\begin{eqnarray}
P_i^\mu & =&k_i^\mu,  \qquad J_i^{\mu \nu} =k_i^\mu \partial_{k_i}^\nu-k_i^\nu \partial_{k_i}^\mu-i S_i^{\mu \nu}\,, \\
D_{i, \widehat{\Delta}_i} &=&k_i \cdot \partial_{k_i}+\widehat{\Delta}_i, \qquad K_{i, \widehat{\Delta}_i}^\mu  =\frac{1}{2} k_i^\mu \partial_{k_i}^2-\left(k_i \cdot \partial_{k_i}\right) \partial_{k_i}^\mu-\widehat{\Delta}_i \partial_{k_i}^\mu-i S_i^{\mu \nu} \partial_{k_i, \nu},\notag
\end{eqnarray}
which represent translations, Lorentz transformations, dilatations, and special conformal transformations, respectively. The spin operator $S_i^{\mu \nu}$ acts on the polarization variables, written in the factorized form of the polarization tensor
\begin{equation}
    S_i^{\mu \nu}=i\left(\epsilon_i^\mu \partial_{\epsilon_i}^\nu-\epsilon_i^\nu \partial_{\epsilon_i}^\mu\right).
\end{equation}
It is important to emphasize that the conformal weight $\widehat{\Delta}_i$ appearing in the momentum-space conformal generators should not be identified \textit{a priori} with either the canonical scaling dimension of the graviton field or an intrinsic conformal dimension of a one-particle asymptotic state. In the construction of Loebbert et al., the conformal weight $\widehat{\Delta}_i$  parametrizes the representation of the conformal algebra acting on the $i^{\rm th}$ external leg of the scattering amplitude. Its value is fixed by dilatation invariance and depends explicitly on the particle multiplicity. The physical interpretation of this multiplicity-dependent weight remains unclear. Establishing whether it admits a natural interpretation in terms of celestial conformal dimensions is one of the purposes of the present work.

The action of the conformal generators on the full amplitude is realized by summing over all external legs,
\begin{equation}
    G_{\widehat{\Delta}}=\sum_{i=1}^{n}G_{i, \widehat{\Delta}}.
\end{equation}
The n-point scattering amplitudes are Poincaré invariant. The $\delta-$function ensures translation invariance, $P^{\mu}\mathcal{M}_{n}=0$. The Lorentz generator commutes with the $\delta-$function, $[J_{\mu \nu}, \delta^{(d)}(P)]=0$. Therefore, invariance of the complete amplitude requires the stripped amplitude to be annihilated by the total Lorentz generator, including both the orbital action on momenta and the spin action on polarization vectors. Despite the fact that the polarization vectors are not Lorentz vectors, the combinations $\epsilon_{i}\cdot \epsilon_{j}, \epsilon_{i}\cdot k_{j}$ transform as scalars 
\begin{eqnarray}\label{Lorentz invariance}
    J^{\mu \nu}(k_{i}\cdot k_{j})=0,\qquad J^{\mu \nu}(\epsilon_{i}\cdot k_{j})=0,\qquad J^{\mu \nu}(\epsilon_{i}\cdot \epsilon_{j})=0.
\end{eqnarray}
Since the generator $J^{\mu \nu}$ is a first-order differential operator (linear in both derivatives $\partial_{k_{i}}$ and $\partial_{\epsilon_{i}}$), it satisfies the Leibniz rule: $J^{\mu \nu}\left(A(k, \epsilon)B(k, \epsilon)\right)= (J^{\mu \nu}A)B+A(J^{\mu \nu}B).$  Therefore, since graviton amplitudes are constructed from products of these Lorentz-invariant building blocks, the amplitude itself is Lorentz invariant, satisfying $J^{\mu \nu}\mathcal{M}_{n}=0.$

According to \cite{Loebbert:2018xce}, the n-point scattering amplitudes of gravitons in the momentum basis exhibit a hidden conformal symmetry in arbitrary spacetime dimensions, although this symmetry is not manifest at the level of the Einstein–Hilbert action. Dilatation invariance follows from the degree of homogeneity of the full amplitude \eqref{complete homo graviton}. In particular, Euler's theorem for a homogeneous function implies 
\begin{eqnarray}
    D_{\widehat{\Delta}}\mathcal{M}_{n}  =\left(2-d+\sum_{i=1}^n\widehat{\Delta}_{i}\right)\mathcal{M}_{n},
\end{eqnarray}
so that the amplitude is invariant under dilatations provided that\footnote{In \cite{Loebbert:2018xce}, the authors set $\widehat{\Delta}_i=\widehat{\Delta}$ for all $i$, thereby finding that the scaling dimension assigned to each external leg depends on the multiplicity of the amplitude, $\widehat{\Delta}=\frac{d-2}{n}$. } \cite{Loebbert:2018xce}
\begin{eqnarray}\label{loebbert sum}
    \sum_{i=1}^n\widehat{\Delta}_{i}=d-2.
\end{eqnarray}

The action of the special conformal generators $K_{\widehat{\Delta}}^{\mu}$ is more subtle, as their derivatives do not generally preserve the momentum-conservation, on-shell, and transversality constraints. Nevertheless, Loebbert et al. showed that the residual terms cancel when the stripped graviton amplitudes are expressed in a manifestly permutation-symmetric form \eqref{permutation gravitones}, independently of the common conformal weight $\widehat{\Delta}$ in the cases examined \cite{Loebbert:2018xce}. The condition \eqref{loebbert sum}, fixed by dilatation invariance, then ensures the appropriate action on the momentum-conserving delta function, completing the conformal Ward identities. 

The corresponding differential annihilation identities were subsequently proved for arbitrary multiplicity in \cite{Nutzi:2019ufl}, although their interpretation as a genuine conformal symmetry acting on the physical asymptotic Hilbert space remains subtle.
 
In this work, we seek to establish a connection between the scaling dimension introduced by Loebbert et al. \cite{Loebbert:2018xce} and the scaling dimension that arises in celestial holography.

\section{Celestial amplitudes and the connection with \mbox{Loebbert}, Mojaza, and Plefka} \label{Celestial amplitudes and the connection with Loebbert et al}

Holography provides a powerful framework in which gravitational theories can be reformulated in terms of lower-dimensional quantum systems. While this correspondence is best understood in asymptotically anti-de Sitter spacetimes, its realization in asymptotically flat spacetime remains considerably less developed. Celestial holography offers a promising approach to this problem by recasting the flat-space $S$-matrix in a basis adapted to the geometry of null infinity \cite{Strominger:2017zoo, Pasterski:2016qvg, Pasterski:2017kqt, Pasterski:2017ylz}.  In this formulation, scattering amplitudes are mapped to correlation functions on the celestial sphere, where the Lorentz group acts as the global conformal group. The transformation from momentum eigenstates to conformal boost eigenstates is implemented by a Mellin transform over the external energies, thereby replacing the energy dependence of each asymptotic particle by a conformal dimension ($\Delta_i$). This reformulation makes conformal symmetry manifest and provides a natural setting in which asymptotic symmetries, soft theorems, and the analytic structure of scattering amplitudes can be investigated from a holographic perspective.

As usual, we can parametrize all external null momenta in $\mathbb{R}^{1, d-1}$ as $ k^{\mu}_{i}=\eta_{i}\omega_{i} q^{\mu}_{i}(z_{i}, \bar{z}_{i})$, with $q^{\mu}_{i}(z_{i}, \bar{z}_{i})$ given by \eqref{momentumparametrizationD}. The celestial amplitudes are scattering processes described in boost eigenstates, also known as the \textit{conformal basis}, instead of the standard momentum basis. The change of basis is performed by the Mellin transformation
\begin{eqnarray}\label{Mellin Transf}
     \widetilde{\mathcal{M}}(\{\Delta_{i}, \vec{z}_{i}\})&=&\int^{\infty}_{0}\prod^{n}_{i=1}\left(d\omega_{i}\, \omega_{i}^{\Delta_{i}-1}\right)\mathcal{M}(\{\omega_{i},\vec{z}_{i}\}),
\end{eqnarray}
where the $\Delta_i$ are complex numbers, $\Delta=\operatorname{Re}\Delta+i\lambda$, with $\lambda\in\mathbb{R}$. The celestial amplitude $\widetilde{\mathcal{M}}(\{\Delta_{i}, \vec{z}_{i}\})$ transforms as an n-point correlation function in
a $(d-2)$-dimensional CFT on the celestial sphere. In particular, in the four-dimensional case, when the Lorentz group $SL(2, \mathbb{C})$ acts as the two-dimensional
global conformal group on the celestial sphere at infinity, we have
\begin{eqnarray}
    \widetilde{\mathcal{M}}\left(\lambda_j, \frac{a z_j+b}{c z_j+d}, \frac{\bar{a} \bar{z}_j+\bar{b}}{\bar{c} \bar{z}_j+\bar{d}}\right)=\prod_{j=1}^n\left[\left(c z_j+d\right)^{\Delta_j+\ell_j}\left(\bar{c} \bar{z}_j+\bar{d}\right)^{\Delta_j-\ell_j}\right] \widetilde{\mathcal{M}}\left(\lambda_j, z_j, \bar{z}_j\right).
\end{eqnarray}
Under an $SL(2, \mathbb{C})$ transformation, the momentum $k^{\mu}_{i}$ must transform covariantly, $k^{\mu}_{i}\to \Lambda^{\mu}_{\;\nu}k^{\nu}_{i}$. Then, under an $SL(2, \mathbb{C})$ transformation, 
\begin{eqnarray}
    z_{i}\rightarrow z'_i=\frac{az+b}{cz+d},\qquad ad-bc=1,
\end{eqnarray}
we get 
\begin{eqnarray}\label{sl(2, z) on energy}
    \Lambda^{\mu}_{\;\nu}q^{\nu}_{i}(z, \bar{z})=|cz+d|^{2}q^{\mu}_{i}(z', \bar{z}'),\qquad \omega'_{\,i}=|cz+d|^2 \omega_{i}.
\end{eqnarray}

Celestial amplitudes \eqref{Mellin Transf} are highly sensitive to the IR/UV behavior of the original amplitudes. Consequently, for convergence reasons, the Mellin transformation  \eqref{Mellin Transf} exists in general only for a specific range of the real parts of the conformal dimensions $\Delta$, determined by the asymptotic behavior of the function being transformed. This range is called the fundamental strip of the Mellin transformation. To illustrate this, consider a function with asymptotic behavior 
\begin{equation}
    f(\omega)\sim \omega^{a},\quad \omega\to 0 \qquad\qquad \& \qquad\qquad f(\omega)\sim \omega^{-b},\quad \omega\to \infty,
\end{equation}
with $a, b>0$. Convergence therefore requires, respectively, $\operatorname{Re}\Delta>-a$ and $\operatorname{Re}\Delta<b$, such that
\begin{equation}
    -a<\operatorname{Re}\Delta<b,
\end{equation}
is the so-called fundamental strip. Performing the Mellin transformation within the fundamental strip yields analytic functions.

\begin{figure}[!ht]
    \centering
    \includegraphics[width=0.35\textwidth]{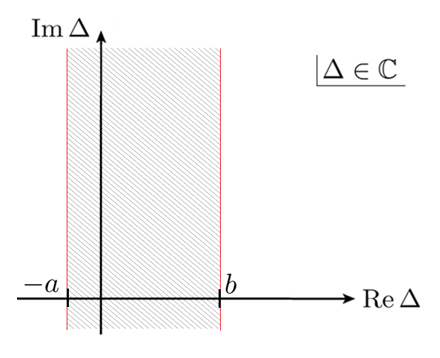} 
    \caption{The fundamental strip of the Mellin transformation.} \label{FigureFundamentalStrip}
\end{figure}

String theory amplitudes provide a prototypical example. In the high-energy regime, the momentum-space amplitudes exhibit exponential suppression (at fixed-angle scattering), which ensures the existence of a well-defined celestial representation \cite{Stieberger:2018edy, Donnay:2023kvm, Castiblanco:2024hnq, CanazasGaray:2025xlh}. Schematically, we may write 
\begin{equation}\label{string example}
    f_{\textrm{string}}(\omega)\sim\omega^{q}e^{-\alpha' \omega^{r}},
\end{equation}
with $q, r >0$. In this case, the fundamental strip is $-q<\operatorname{Re}\Delta<\infty$, such that the Mellin transformation reads
\begin{equation}\label{celestial string example}
 \widetilde{f}_{\textrm{string}}(\Delta)= \frac{(\alpha')^{-\frac{\Delta+q}{r}}}{r}\Gamma\left( \frac{\Delta+q}{r}\right).
\end{equation}
Once the Mellin transform has been evaluated within its fundamental strip, the resulting expression can be meromorphically continued to the complex $\Delta$-plane. In the present case, this continuation is provided by the Gamma function and exhibits simple poles at
\begin{equation}
    \Delta=-q-nr,\qquad n=0, 1, 2, \dots.
\end{equation}
The pole structure of the analytically continued Mellin amplitude provides a direct encoding of the low-energy expansion of the original momentum-space amplitude \cite{Arkani-Hamed:2020gyp}. Indeed, expanding around $\omega\to 0$, we obtain $ f_{\textrm{string}}(\omega)=\sum_{n=0}^{\infty}a^{\textrm{IR}}_{n}\omega^{nr+q}$, where $a^{\textrm{IR}}_{n}=\frac{(-\alpha')^n}{n!}$ are the IR expansion coefficients. Correspondingly, on the celestial side, $\operatorname{Res}_{\Delta=-q-nr}\widetilde{f}_{\textrm{string}}(\Delta)=\frac{(-\alpha')^n}{n!}=a^{\textrm{IR}}_{n}$. By contrast, the exponential suppression at large $\omega$ removes any upper boundary of the fundamental strip and prevents the appearance of an analogous sequence of poles associated with ultraviolet power-law behavior.

In contrast, this work focuses on quantum field theory amplitudes, which exhibit a characteristic power-law dependence on energy, namely $M(\omega)\sim \omega^{c}$, with $c$ some real number. Here, the fundamental strip collapses to a line, and the celestial amplitudes are no longer analytic in the usual sense; they acquire a (tempered) distributional nature \cite{Borji:2024pvg}. This captures the “anti-Wilsonian” character emphasized in  \cite{Arkani-Hamed:2020gyp}: a truncated effective field theory (EFT) amplitude with power-law behavior $\omega^q$ and its ultraviolet completion, \eqref{string example}, may agree in the low-energy regime in momentum space, while leading to qualitatively different celestial representations. The former may exist only in a distributional sense, giving rise to a Dirac delta, whereas the latter can define a well-behaved meromorphic function.

Let us review the graviton case without specifying the explicit form of the amplitudes.

Since the energies are real and strictly positive variables, it is natural to introduce a change of variables that separates the total energy scale from the relative energy fractions. This can be achieved by introducing coordinates on an $(n-1)$-simplex, $\mathcal{S}_{n-1}=\{(y_1, \cdots, y_n): y_i\geq 0,\quad \sum_{i=1}^n y_i=1 \}$, through
\begin{eqnarray}\label{simplex coord}
   && \omega=\sum_{i=1}^n \omega_i, \qquad y_k=\frac{\omega_k}{\omega} \quad(k=1, \ldots, n-1),\notag\\
   && \omega_n=\omega\left(1-\sum_{j=1}^{n-1} y_j \right)\equiv \omega y_{n}.
\end{eqnarray}
In these new variables, the n-graviton Mellin transformation takes the form
\begin{equation}
    \widetilde{\mathcal{M}}_{n}\left(\left\{\Delta_i, \vec{z}_i\right\}\right)=\int^{\infty}_{0}  d\omega \,\omega^{\sum_{j=1}^{n}\Delta_j-1}\!\int_{\mathcal{S}_{n-1}}\prod_{j=1}^{n-1}dy_j \prod_{j=1}^{n-1}y_{j}^{\Delta_{j}-1}\!\left( 1-\sum_{k=1}^{n-1}y_k\right)^{\Delta_{n}-1}\!\!\mathcal{M}_{n}(\{\omega y_i,\vec{z}_{i}\}),
\end{equation}
The $n-$point graviton amplitude is a homogeneous function of the external momenta as shown in
\eqref{complete homo graviton}. Consequently, the dependence on the common energy scale can be factored out of the graviton amplitude within the Mellin transformation, in particular
\begin{equation}
    \mathcal{M}_{n}(\{\omega y_i,\vec{z}_{i}\})=\omega^{2-d}\mathcal{M}_{n}(\{ y_i,\vec{z}_{i}\}),
\end{equation}
such that
\begin{equation}
    \widetilde{\mathcal{M}}_{n}\left(\left\{\Delta_i, \vec{z}_i\right\}\right)=\left(\int^{\infty}_{0}  d\omega \,\omega^{\sum_{j=1}^{n}\Delta_j-1+2-d}\right)\int_{\mathcal{S}_{n-1}}\prod_{j=1}^{n-1}dy_j \prod_{j=1}^{n-1}y_{j}^{\Delta_{j}-1}\left( 1-\sum_{k=1}^{n-1}y_k\right)^{\Delta_{n}-1}\!\!\mathcal{M}_{n}(\{y_i,\vec{z}_{i}\}).
\end{equation}
We note that the integral over $\omega$ converges only, in a distributional sense, when the real parts of the $\Delta_j$, and in particular their sum, take a specific value fixed by the degree of homogeneity of the graviton amplitudes,
\begin{eqnarray}\label{celestial conform dimension grav}
    \sum_{j=1}^n \Delta_j=d-2+i \sum_{j=1}^n\lambda_j,
\end{eqnarray}
such that the integral reduces to
\begin{eqnarray}\label{Dirac delta lambda}
     \int^{\infty}_{0} d\omega\,\omega^{i\sum_{j= 1}^n\lambda_{j}-1}=2\pi\delta\left(\sum_{j= 1}^n\lambda_{j} \right),
\end{eqnarray}
therefore
\begin{equation}\label{celestial n gravitons delta lambda}
    \widetilde{\mathcal{M}}_{n}\left(\left\{\Delta_i, \vec{z}_i\right\}\right)=2\pi\delta\left(\sum_{j=1}^{n}\lambda_j\right)\int_{\mathcal{S}_{n-1}}\prod_{j=1}^{n-1}dy_j \prod_{j=1}^{n-1}y_{j}^{\Delta_{j}-1}\left( 1-\sum_{k=1}^{n-1}y_k\right)^{\Delta_{n}-1}\!\!\mathcal{M}_{n}(\{y_i,\vec{z}_{i}\}).
\end{equation}
We note that the condition required for the integral over $\omega$ to converge in the distributional sense, \eqref{celestial conform dimension grav}, is equivalent to requiring that the sum of the real parts of the $\Delta_j$ coincide with the sum of the momentum-space conformal dimensions found by Loebbert et al. \cite{Loebbert:2018xce}, 
\begin{eqnarray}\label{conection with Loebbert}
    \sum_{j=1}^n \operatorname{Re}\Delta_j= \sum_{j=1}^n \widehat{\Delta}_j=d-2.
\end{eqnarray}
This result differs from the prescription commonly adopted in the literature where, for example, the conformal dimensions of scalar and gluon states are taken to belong to the principal continuous series, namely $\operatorname{Re}\Delta_j=\frac{d-2}{2}$. 

Finally, it is worth briefly discussing the implications of the above for the realization of the symmetries in the celestial basis. In the momentum basis, the complete amplitude is, in particular, translation invariant,  $P^{\mu}\mathcal{M}_n=0$. Consequently, it is intrinsically distributional, as made manifest by the momentum-conserving Dirac delta function, $\mathcal{M}_n=\left( \frac{\kappa_d}{2}\right)^{n-2}\delta^{(d)}(P)M_n$. In the conformal basis, translations are not realized as ordinary differential operators acting locally on the celestial coordinates, $(z_i, \bar{z}_i)$. Instead, the momentum generator acts as a shifting operator, increasing the conformal dimension of each external particle by one unit \cite{Stieberger:2018onx}
\begin{eqnarray}
    \sum_{j=1}^n\eta_j q_j^{\mu}e^{\partial_{\Delta_j}}\widetilde{\mathcal{M}}_n(\Delta_i)=\sum_{j=1}^n\eta_j q_j^{\mu}\widetilde{\mathcal{M}}_n(\Delta_j+1)=0.
\end{eqnarray}
On the other hand, spacetime dilatations are realized algebraically in the celestial basis. Just as the momentum-conserving Dirac delta function makes translational invariance manifest in the momentum basis, the delta-function support \eqref{Dirac delta lambda} makes the dilatation invariance of the conformal amplitudes manifest. Mellin transforming the dilatation operator acting on the amplitude, and using \eqref{celestial conform dimension grav}, yields
\begin{eqnarray}\label{celestial dilatations}
   \widetilde{D_{\widehat{\Delta}}\mathcal{M}_{n}}&=& \left[\sum_{i=1}^n(\widehat{\Delta}_{i}-\Delta_i)\right]\widetilde{\mathcal{M}_{n}},\notag\\
   &=&-\left(i\sum_{j=1}^n \lambda_j\right) \widetilde{\mathcal{M}_{n}} =0.
\end{eqnarray}
Special conformal transformations have a more intricate form, since they are generated by a second-order operator. Nevertheless, the celestial generator can be factorized into a part that acts only on the celestial coordinates $(z_i, \bar{z}_i)$, and another part that generates a negative shift in the conformal dimensions
\begin{equation}
     \widetilde{K}^{\mu}_{\Delta}=\sum_{i=1}^n \mathcal{D}_i^{\mu}(\Delta_i,  z^a, \partial_{z^a} )e^{-\partial_{\Delta_i}},
\end{equation}
where $\mathcal{D}^{\mu}(\Delta_i,, z^a, \partial_{z^a} )$ is a second-order operator in the celestial sphere coordinates.  Comparing with celestial translations, which generate a positive shift in the conformal dimensions, special conformal transformations generate a negative shift. This is consistent with the structure of an ordinary CFT, where the translation generators $P_\mu$ raise the scaling dimension, while the special conformal generators $K_\mu$ lower it, which is a consequence of the conformal algebra, 
\begin{equation}
    \left[D, P_\mu\right]=P_\mu, \quad\left[D, K_\mu\right]=-K_\mu.
\end{equation}
Unlike momentum-space dilatations, whose scaling properties admit a direct interpretation in the celestial basis \eqref{celestial dilatations}, the special conformal transformations do not have an equally straightforward celestial realization.

\subsection{Conformally soft theorem in gravity}

Conformally soft theorems provide the celestial counterpart of the usual momentum-space soft theorems \cite{Donnay:2018neh,Puhm:2019zbl,Adamo:2019ipt, Guevara:2019ypd}. Under the Mellin transform, the leading soft graviton behavior is mapped to a singularity at $\Delta_k=1$. In this section, we review this correspondence and show that the scaling constraint \eqref{conection with Loebbert} is preserved under leading conformally soft factorization.

Consider the $k$-th graviton becoming soft, with $k\neq n$. Introducing the total hard energy $\omega_H=\sum_{i\neq k}\omega_i$, the limit $\omega_k\to0$, with $\omega_H$ held fixed, corresponds to $y_k\to0$ in simplex coordinates \eqref{simplex coord} such that
\begin{equation}
    \begin{aligned}
        \omega\to &\, \omega_{H}, \qquad y_{i\neq k}\to\frac{\omega_i}{\omega_H}, \qquad y_k\to 0\\
        \omega_n=&\,\omega_H\left( 1-\sum_{i\neq k}^{n-1}y_i\right).
    \end{aligned}
\end{equation}
At tree level, Weinberg's leading soft graviton theorem \cite{Weinberg:1964ew,Weinberg:1965nx} takes the form
\begin{equation}\label{Weinberg soft}
    \mathcal{M}_{n}=\frac{1}{y_k}S^{(0)}_k\mathcal{M}_{n-1}+\mathcal{O}(y_k^0),
\end{equation}
where the leading soft factor is defined as
\begin{equation}
     S^{(0)}_k= \sum_{i\neq k}^{n} y_i  \frac{\eta_i}{\eta_k}\frac{(\epsilon_k\cdot q_i)^2}{2 q_k\cdot q_i}\equiv \sum_{i\neq k}^{n} y_i S_{i k}^{(0)}  .
\end{equation}
To obtain its celestial counterpart, we isolate the Mellin integral associated with the soft graviton. Writing $\Delta_k=\operatorname{Re}\Delta_k+i\lambda_k$, the corresponding contribution to the celestial amplitude contains (see   \eqref{celestial n gravitons delta lambda})
\begin{equation}
    I_k=\int dy_k\,y_k^{\Delta_k -1}\left( 1-y_k-\sum_{l\neq k}^{n-1}y_l\right)^{\Delta_{n}-1}\!\!\mathcal{M}_{n}.
\end{equation}
The conformally soft limit is achieved by taking $\lambda_k\to 0$, thereby exposing the poles that give rise to the celestial soft theorems. To make this singular behavior explicit, it is convenient to introduce the (distributional) representation
\begin{equation}\label{dirac rep}
    \delta(y_k)=\lim _{\lambda_k \rightarrow 0} \frac{i \lambda_k}{2}y_k^{i \lambda_k-1}.
\end{equation}
Here, we adopt the symmetric boundary convention for the Dirac delta function, such that $\int_0^\infty dy\,\delta(y)f(y)=\frac12 f(0)$,  without requiring $f(y)$ to be symmetric. Substituting the leading soft behavior of the momentum-space amplitude, the relevant integral becomes
\begin{eqnarray}\label{second line conf mellin 3} 
   I_k=\lim_{\lambda_k\to 0}\frac{2}{i\lambda_k}\int dy_k\,\delta(y_k)\,y_k^{\operatorname{Re}\Delta_k -1}\left( 1-y_k-\sum_{l\neq k}^{n-1}y_l\right)^{\Delta_{n}-1}\!\!\sum_{i\neq k}^{n} y_i S_{i k}^{(0)} \mathcal{M}_{n-1}.
\end{eqnarray}
To keep the notation light, we have omitted the integration limits for the simplex variables $y_k$ over the $(n-1)-$simplex.  Integrating over the simplex yields a sequence of nested integrals. This complication can be resolved by inserting a new $\delta$-function that imposes the simplex constraint, namely,
\begin{eqnarray}\label{Integral delta simplex}
    \int_{\mathcal{S}_{n-1}}\prod_{j=1}^{n-1}dy_j F\left(\{y_i\}\right)&=& \int_{0}^1 dy_1 \int_{0}^{1-y_1}dy_2 \cdots \int_{0}^{1-\sum_{k=1}^{n-2}y_k}dy_{n-1}F\left(\{y_i\}\right),\notag\\
    &=&\int_{0}^\infty  \prod_{k=1}
^n dy_k\, \delta\left(1-\sum^{n}_{k=1}y_k\right)F(y_1, \cdots, y_n),
\end{eqnarray}
where, as a shorthand notation, we have written $\left(\{y_i\}\right)=\left(y_1, \cdots, y_{n-1}, 1-\sum^{n-1}_{k=1}y_k\right)$. It is important to note that in the second line, with the incorporation of the $\delta-$function, $y_{n}$ now plays the role of an independent variable.

Motivated by \eqref{Integral delta simplex}, we can treat the integral limits in \eqref{second line conf mellin 3} in a similar fashion, such that the $\delta-$function can act as usual. To obtain a non-vanishing result, the real part of the celestial conformal dimension of the soft graviton must satisfy $\operatorname{Re}\Delta_k=1$. Therefore, we obtain the leading conformally soft expansion of the celestial graviton amplitude around $\lambda_k\to 0$,
\begin{equation}\label{conformally soft final}
\begin{aligned}
  \widetilde{\mathcal{M}}_{n}\left(\left\{\Delta_i, \vec{z}_i\right\}\right)&=\frac{2\pi}{i\lambda_k} \delta\left(\sum_{j\neq k}^{n}\lambda_j\right)\int\prod_{j\neq k}^{n-1}dy_j \prod_{j\neq k}^{n-1}y_{j}^{\Delta_{j}-1}\left( 1-\sum_{l\neq k}^{n-1}y_l\right)^{\Delta_{n}-1}\!\sum_{i\neq k}^{n} y_i S_{i k}^{(0)} \mathcal{M}_{n-1}+\mathcal{O}(\lambda_k^0),\\
    &\equiv \frac{1}{i\lambda_{k}}\sum_{i\neq k}^{n} S_{i k}^{(0)} \widetilde{\mathcal{M}}_{n-1}(\Delta_1, \dots, \Delta_i+1, \dots, \Delta_n )+\mathcal{O}(\lambda_k^0).
\end{aligned}
\end{equation}
Equivalently, the leading conformally soft graviton theorem is obtained by extracting the residue of the simple pole at $\Delta_k=1$. The shift $\Delta_i\to\Delta_i+1$ originates from the factor $y_i$ in Weinberg's soft theorem and can be expressed through the operator $e^{\partial_{\Delta_i}}$ 
\begin{eqnarray}\label{shift op}
    e^{\partial_{\Delta_i}}\widetilde{\mathcal{M}}_{n-1}(\Delta_1, \dots, \Delta_i, \dots, \Delta_n )=\widetilde{\mathcal{M}}_{n-1}(\Delta_1, \dots, \Delta_i+1, \dots, \Delta_n ).
\end{eqnarray}
The soft graviton theorem can be understood as the Ward identity associated with the supertranslation current \cite{Strominger:2013jfa}. The OPE of the supertranslation current acting on an operator, after taking the Mellin transform, induces a shift in the conformal dimensions $\Delta$, as given in \eqref{shift op}.

In the celestial representation, the leading soft limit corresponds to $\lambda_k\to0$, with $\operatorname{Re}\Delta_k=1$, as shown in \eqref{conformally soft final}. Although this may appear to conflict with the scaling constraint \eqref{conection with Loebbert}, the shift of a hard conformal dimension ensures its preservation. Indeed, before taking the soft limit,
\begin{equation}\label{unshifted sum}
       \operatorname{Re}\Delta_{k}+\sum_{i\neq k}^n \operatorname{Re}\Delta'_{i}=d-2,
\end{equation}
where we have isolated the soft contribution from the hard one,  with $\Delta_i'$ denoting the unshifted hard conformal dimensions. Since conformally soft factorization shifts one hard dimension by one unit, $\Delta_j'\to\Delta_j=\Delta_j'+1$, we obtain from \eqref{unshifted sum} 
\begin{eqnarray}
    \sum_{i\neq k}^n \operatorname{Re}\Delta_{i}&=&d-2-\operatorname{Re}\Delta_{k}+1=d-2,
\end{eqnarray}
where we used $\operatorname{Re}\Delta_k=1$. Thus, the scaling constraint is preserved by the hard celestial amplitudes appearing in the leading conformally soft factorization.

\section{Celestial gravitons in arbitrary dimensions}

In this section, we consider the cubic decomposition of tree-level graviton amplitudes in arbitrary spacetime dimensions and study its Mellin transformation. This representation is particularly useful for our purposes because, after expressing the propagators in a suitable form, it allows the amplitude to be rewritten such that its dependence on the external energies is factorized into definite powers of $\omega_i$. This makes the subsequent Mellin transformation considerably more transparent. We derive a novel representation of the celestial amplitude in terms of a multivariable hypergeometric function for any dimension of spacetime. 

We now proceed to the celestial basis. To this end, it is convenient to introduce the simplex variables defined in \eqref{simplex coord}, in terms of which the amplitude \eqref{factorized M graviton} takes the form 
\begin{equation}\label{factorized M graviton Simplex}
    M_n=\omega^2 \sum_{g\in\Gamma^{(3)}_n}\left[\sum_{\alpha}D_{g, \alpha}(q, \epsilon) \int_{\mathcal{C}_g}  \left(\prod_{e\in g}[d\bm{\nu}_e]\,Z_e(\bm{\nu}_e)\right)\left(\prod_{i=1}^{n-1}y_i^{\theta^{( \alpha)}_i(\bm{\nu})}\right)\left( 1-\sum_{j=1}^{n-1}y_j\right)^{\theta^{( \alpha)}_n(\bm{\nu})}\right],
\end{equation}
where we have used $\sum_{i=1}^n  \theta^{( \alpha)}_i(\bm{\nu})=2$, factoring out the overall $\omega^2$ dependence. Applying the Mellin transformation, we obtain\footnote{The Jacobian of the transformation is $\prod_{j=1}^n d\omega_j=\omega^{n-1}  d\omega \prod_{j=1}^{n-1}dy_j$.}
\begin{equation}\label{Mellin Gravitones 1}
\begin{aligned}
    \widetilde{\mathcal{M}}_{n}=&\left( \frac{\kappa_d}{2}\right)^{n-2}\int_{0}^{\infty} \prod_{j=1}^{n}\frac{d\omega_{j}}{\omega_{j}}\omega_{j}^{\Delta_j}\delta^{(d)}(P)M_{n},\\
    =&\left( \frac{\kappa_d}{2}\right)^{n-2}\left(\int_{0}^{\infty} d\omega\,\omega^{-(d-2)-1+\sum_{j}\Delta_j}\right)\sum_{g\in\Gamma^{(3)}_n}\left[\sum_{\alpha}D_{g, \alpha}(q, \epsilon) \int_{\mathcal{C}_g}  \left(\prod_{e\in g}[d\bm{\nu}_e]\,Z_e(\bm{\nu}_e)\right)\right.\\
    &\times\left. \int\limits_{\mathcal{S}_{n-1}}\left(\prod_{i=1}^{n-1}dy_i\,y_i^{\Delta_i-1+\theta^{( \alpha)}_i(\bm{\nu})}\right)\delta^{(d)}(Y)\left( 1-\sum_{j=1}^{n-1}y_j\right)^{\Delta_n-1+\theta^{( \alpha)}_n(\bm{\nu})}\right].
\end{aligned}
\end{equation}
Here, we have used the momentum-conserving delta function
\begin{equation}\label{delta simplex}
    \delta^{(d)}(P)=\omega^{-d}\delta^{(d)}(Y),
\end{equation}
where the vector $Y^\mu$ is defined as
\begin{equation}\label{Y def}
    Y^\mu
=\sum_{i=1}^{n-1}\eta_i y_i q_i^\mu
+\eta_n\left(1-\sum_{i=1}^{n-1}y_i\right) q_n^\mu.
\end{equation}
To evaluate the simplex integral in Eq.~ \eqref{Mellin Gravitones 1}, we proceed in three steps. First, the expression involves $(n-1)$ integrations over the simplex variables $y_i$, while $y_n=1-y_1-y_2-\cdots -y_{n-1}$ is held fixed by the simplex constraint.  Alternatively, $y_n$ can be promoted to an independent integration variable, provided that the simplex constraint is imposed by means of a Dirac delta-function \eqref{Integral delta simplex}. Second, we introduce the Fourier representation of the momentum-conserving delta function, 
\begin{equation}\label{delta series}
   \delta^{(d)}(Y)=\int \frac{d^d X}{(2\pi)^d}\,e^{i Y\cdot X},
\end{equation}
where $Y$ is defined in \eqref{Y def}. Third, as discussed in Section \ref{Celestial amplitudes and the connection with Loebbert et al}, the integral over the overall energy scale $\omega$ in \eqref{Mellin Gravitones 1} can be performed in the distributional sense by imposing the condition \eqref{conection with Loebbert}. Combining these ingredients, we obtain
\begin{equation}\label{Mellin Gravitones 2}
\begin{aligned}
    \widetilde{\mathcal{M}}_{n}=&\left( \frac{\kappa_d}{2}\right)^{n-2}2\pi\delta\left( \sum_{i=1}^n \lambda_i\right)\sum_{g\in\Gamma^{(3)}_n}\left[\sum_{\alpha}D_{g, \alpha}(q, \epsilon) \int_{\mathcal{C}_g} \left(\prod_{e\in g}[d\bm{\nu}_e]\,Z_e(\bm{\nu}_e)\right)\right.\\
    &\times\left. \int \frac{d^d X}{(2\pi)^d}\int_{0}^\infty \left(\prod_{i=1}^{n}dy_i\,y_i^{\gamma^{(\alpha)}_i -1}\right)\delta\left(1-\sum^{n}_{k=1}y_k\right)e^{i\sum_{k=1}^n y_k \xi_k}\right],
\end{aligned}
\end{equation}
where we have defined $\xi_i=\eta_i q_{i}\cdot X$ and 
\begin{equation}\label{gamma (alpha)}
    \gamma^{( \alpha)}_i=\Delta_i+\theta^{( \alpha)}_i(\bm{\nu}).
\end{equation}
For notational convenience, we have omitted  the dependence on the Mellin–Barnes variables $\bm{\nu}$ in the exponents $ \gamma^{( \alpha)}_i$. We now perform the simplex integration at fixed $X^{\mu}$. For fixed $X^{\mu}$, the exponential admits an absolutely and uniformly convergent Taylor expansion on the simplex. Therefore, we may write
\begin{equation}
        e^{iY\cdot X}=\sum_{m_1, m_2, \cdots, m_n=0}^{\infty}\prod_{k=1}^n\frac{(iy_k\xi_k)^{m_k}}{m_k!}.
\end{equation}
Assuming initially $ \operatorname{Re}\gamma_i^{(\alpha)}>0$ for all $i$, the simplex integrals can be evaluated term by term via the multivariate beta function \cite{Kim:2023SchwingerFeynman}
\begin{equation}\label{integral beta simplex}
    \begin{aligned}
        \int_{0}^{\infty} \left(\prod_{i=1}^{n}dy_i\, y_i^{\gamma_i^{(\alpha)}-1}\right)\delta\left(1-\sum^{n}_{k=1}y_k\right)e^{iY\cdot X}&=\sum_{m_1, \dots, m_n=0}^\infty \left(\prod_{k=1}^n\frac{(i\xi_k)^{m_k}}{m_k!} \right)\frac{\prod_{k=1}^{n}\Gamma(\gamma^{( \alpha)}_k+m_k)}{\Gamma\left(\sum_{k=1}^n (\gamma^{( \alpha)}_k+m_k) \right)}\\
        &=\frac{\prod_{k=1}^{n}\Gamma(\gamma_k^{(\alpha)})}{\Gamma\left(\sum_{k=1}^n \gamma^{( \alpha)}_k \right)}\sum_{m_1, \dots, m_n=0}^\infty \frac{\prod_{k=1}^{n}(\gamma^{( \alpha)}_k)_{m_k}}{ \left(\sum_{k=1}^n \gamma^{( \alpha)}_k \right)_{\sum_{k=1}^n m_k}}\\
        &\quad \times\prod_{k=1}^n\frac{(i\xi_k)^{m_k}}{m_k!},
    \end{aligned}
\end{equation}
where we used the definition of the Pochhammer symbol $(x)_n=x(x+1)\cdots(x+n-1)$, 
\begin{equation}
   (A)_{m_i}=\frac{ \Gamma(A+m_i)}{\Gamma(A)},\qquad (A)_0=1.
\end{equation} 
The resulting series is precisely the multivariate confluent Lauricella hypergeometric function \cite{Humbert_1922, SrivastavaSaxena:2005, Bytev:2017jmx, GorbachevIvanovTikhonov:2023}, defined by 
\begin{equation}\label{serie lauricella}
    \Phi_2^{(n)}\left(b_1, \cdots, b_n ; c ; x_1, \cdots, x_n\right)=\sum_{m_1, \cdots, m_n=0}^{\infty} \frac{\left(b_1\right)_{m_1} \cdots\left(b_n\right)_{m_n}}{(c)_{m_1+\cdots+m_n}} \prod_{k=1}^n \frac{x_k^{m_k}}{m_{k}!}.
\end{equation}
Identifying
\begin{equation}  
 b_k=\gamma_k^{(\alpha)}, \qquad c=\sum_{k=1}^n \gamma^{( \alpha)}_k,
\qquad
x_k=i\xi_k,
\end{equation}
the simplex integration at fixed $X^\mu$ yields
\begin{equation}
     \int_{0}^{\infty} \left(\prod_{i=1}^{n}dy_i\, y_i^{b_i-1}\right)\delta\left(1-\sum^{n}_{k=1}y_k\right)e^{iY\cdot X}=\frac{\prod_{k=1}^{n}\Gamma(b_k)}{\Gamma\left(c\right)}\Phi_2^{(n)}\left(\textbf{b} ; c ;\textbf{x}\right).
\end{equation}
Once again, for notational simplicity, we have suppressed the $(\alpha)$-dependence of $\textbf{b}$ and $c$. Substituting this result into \eqref{Mellin Gravitones 2}, we obtain the celestial graviton amplitude in the form
\begin{equation}\label{Mellin Gravitones 3}
\begin{aligned}
    \widetilde{\mathcal{M}}_{n}=&\left( \frac{\kappa_d}{2}\right)^{n-2}2\pi\delta\left( \sum_{i=1}^n \lambda_i\right)\sum_{g\in\Gamma^{(3)}_n}\left[\sum_{\alpha}D_{g, \alpha}(q, \epsilon) \int_{\mathcal{C}_g}\left(\prod_{e\in g}[d\bm{\nu}_e]\,Z_e(\bm{\nu}_e)\right) \frac{\prod_{k=1}^{n}\Gamma\left(b_k\right)}{\Gamma\left(c\right) }\right.\\
    &\times\left. \int \frac{d^d X}{(2\pi)^d}   \Phi_2^{(n)}\left(\textbf{b} ; c ;\textbf{x}\right)\right],
\end{aligned}
\end{equation}
The Lauricella representation has been obtained by performing the simplex integration at fixed $X^\mu$, without interchanging the infinite series with the Fourier integral. The remaining Fourier integral in \eqref{Mellin Gravitones 3} is understood in the distributional sense. More precisely, one may introduce a Gaussian regulator $e^{-\varepsilon X_E^2}$, where $\varepsilon>0$ and $X_E^2=\sum_{\mu=0}^{d-1}(X^\mu)^2$ denotes an auxiliary Euclidean norm, and subsequently take the limit $\varepsilon\to0^+$ in the sense of distributions, whenever this limit exists for the corresponding kinematic configuration. A detailed analysis of the corresponding distributional domains and the existence of this limit for general kinematics is beyond the scope of the present work.

Although the first line in  \eqref{Mellin Gravitones 3} may appear somewhat cumbersome, it merely packages several pieces of information in a compact form: the permutation symmetry associated with the bosonic nature of gravitons, encoded in the sum over cubic graphs; the pole structure in the conformal dimensions $\Delta_i$, contained in the Gamma functions $\Gamma(\gamma^{( \alpha)}_k)$; and the dependence on the coordinates of the $(d-2)-$dimensional celestial sphere. The essential outcome of the Mellin transformation is contained in the second line: all the nontrivial dependence generated by the integration over the relative external energies is resummed into a single multivariable confluent Lauricella function $\Phi_2^{(n)}$.  Remarkably, its parameters satisfy $c=\sum_{k=1}^n b_k$ as a consequence of the simplex structure (see Appendix \ref{Dirichlet distributions}), with \begin{equation}\label{sum gamma}
    \sum_{j=1}^n \gamma_j^{( \alpha)}\stackrel{\delta}{=}d.
\end{equation}
where we used the symbol $\stackrel{\delta}{=}$ to indicate that the constraint on the sum of the $\lambda$'s, enforced by the delta function in \eqref{Dirac delta lambda}, has been applied, together with \eqref{conection with Loebbert}. Thus, the complicated energy dependence of an arbitrary $n$-graviton tree amplitude in $d$ spacetime dimensions is reorganized into a universal hypergeometric structure, while the graph-dependent information is isolated in the coefficients and Mellin–Barnes integrals. This separation provides a compact representation of the celestial amplitude and exposes an analytic structure that is largely hidden in momentum space.

Hypergeometric functions have appeared before in celestial amplitudes. MHV gluon amplitudes in four dimensions are given by Aomoto--Gelfand functions \cite{Schreiber:2017jsr}, and
tree-level graviton amplitudes in general dimension are generated by operators
acting on a contact function of the same type \cite{CasaliSharma2020}. It
would be interesting to understand how these representations are connected
with the one derived here.

\subsection{MHV celestial gravitons in \texorpdfstring{$d=4$}{d=4}}

In four dimensions, the spinor-helicity formalism allows the dependence on individual external energies to be factorized explicitly, considerably simplifying the celestial Mellin transform. A further simplification arises in four dimensions upon analytically continuing to Klein space \cite{Melton:2023bjw, Atanasov:2021oyu, Bhattacharjee:2021mdc} and restricting the real parts of the celestial conformal dimensions according to the prescription of \eqref{conection with Loebbert}. In this setting, the hyperbolic foliation of Klein space allows the celestial graviton amplitudes to be recast in terms of $\mathrm{AdS}_3$ contact Witten diagrams. This representation provides a direct bridge to two-dimensional conformal field theory and, in particular, to Liouville theory, since semiclassical Liouville correlation functions can themselves be expressed in terms of scalar contact Witten diagrams (see Appendix A of \cite{Melton:2024akx} or Appendix \ref{Witten contact diagrams and Liouville correlators} of the present work for further details). The same connection between four-dimensional celestial graviton amplitudes and Liouville theory was found in \cite{Mol:2024etg, Mol:2024qct}.

In terms of the simplex variables \eqref{simplex coord}, the MHV $n$-graviton amplitudes in Eq. \eqref{MHV Graviton 2} take the form
\begin{equation}\label{MHV Graviton simplex 1}
    M_{n}(1^- 2^- 3^+\cdots n^+)=\omega^2  Z_n^{(12\cdots n)}\left[\sum_{R}\left(\prod_{k=4}^{n-1} C_{k r_{k}}\right)\left(\prod_{j=1}^{n-1}y_{j}^{\theta_j(R)}\right)\left(1-\sum_{j=1}^{n-1}y_{j} \right)^{\theta_n}\right]+\mathcal{P}(34\cdots n).
\end{equation}
The factor $\omega^{2(n-4)}$ arising from the product of the $\beta_j$ in simplex variables, as shown in \eqref{prodB simplex}, is exactly canceled by the contribution from the sum over helicities, 
\begin{eqnarray}\label{sum helicity}
    \sum_{i=1}^n \ell_i=2(n-4).
\end{eqnarray}
We can now apply the Mellin transform. To this end, we will make use of some of the tools introduced in the $d$-dimensional case. First, the dependence on $\omega$ factorizes into an integral that reproduces the Dirac delta function imposing the constraint on the sum of the $\lambda_j$ \eqref{Dirac delta lambda}, having imposed  \eqref{conection with Loebbert}. Second, we use the fact that the simplex integral can be conveniently rearranged so as to keep $y_n$ as an independent variable, according to \eqref{Integral delta simplex}. Thus, collecting all the simplex-variable dependence into a single product, and using \eqref{delta simplex} together with \eqref{delta series}, the Mellin transformation gives
\begin{equation}\label{MHV mellin 1}
    \begin{aligned}
        \widetilde{\mathcal{M}}_{n}(1^- 2^- 3^+\cdots n^+)=&\left( \frac{\kappa_d}{2}\right)^{n-2}2\pi\delta\left(\sum_{j=1}^n \lambda_j\right)Z_n^{(12\cdots n)}\left[\sum_{R}\left(\prod_{k=4}^{n-1} C_{k r_{k}}\right)   \right.\\
        &\times\left.\int \frac{d^4 X}{(2 \pi)^4}\int_{0}^{\infty}\left(\prod_{i=1}^n d y_i\, y_i^{\gamma_i-1}\right)\delta\left(1-\sum_i y_i\right)e^{iY\cdot X}\right]+\mathcal{P}(34\cdots n),
    \end{aligned}
\end{equation}
where  we defined
\begin{equation}\label{gamma}
    \begin{aligned}
         \gamma_1=\Delta_1-\ell_1+1,&\qquad \gamma_2=\Delta_2-\ell_2,\\
      \gamma_k=\Delta_k-\ell_k+p_k(R),\quad (\textrm{for}\;k=3,\cdots, (n-1)), &\qquad\gamma_{n}=\Delta_n-\ell_n+1.
    \end{aligned}
\end{equation}
The simplex integral in (5.18) can now be evaluated at fixed $X^\mu$, following the procedure developed in the general $d$-dimensional case.  In the present case, however, we have complete control over each exponent $\gamma_i$. Expanding the exponential in a Taylor series and performing the resulting simplex integrals, we obtain the confluent Lauricella hypergeometric function \eqref{serie lauricella}. Consequently, the celestial MHV amplitude takes the form
\begin{equation}\label{MHV celestial 4}
\begin{aligned}
     \widetilde{\mathcal{M}}_{n}(1^- 2^- 3^+\cdots n^+)&=\left( \frac{\kappa_d}{2}\right)^{n-2}2\pi\delta\left( \sum_{j=1}^{n}\lambda_j\right)Z_n^{(12\cdots n)}\left[\sum_{R}\left(\prod_{j=4}^{n-1} C_{j r_j}\right)\frac{\prod_{k=1}^{n}\Gamma(b_k)}{\Gamma\left(c\right)}\right.\\
     &\times\left.\int \frac{d^4 X}{(2 \pi)^4} \Phi_2^{(n)}(\textbf{b}; c; \textbf{x})\right]+\mathcal{P}(34\cdots n),
\end{aligned}  
\end{equation}
where
\begin{equation}
 \begin{aligned}   
 b_k= \gamma_k, \qquad c=\sum_{i=1}^n\gamma_i,
\qquad
x=(i\xi_1, i\xi_2,\dots, i\xi_n  ).
 \end{aligned}
\end{equation}
As in the $d-$dimensional case, the constraint \eqref{sum gamma} remains unchanged
\begin{equation}\label{c constraint} c=2+\sum_{i=1}^{n}\Delta_i,\stackrel{\delta}{=}4.
\end{equation}
Finally, let us briefly derive the differential equation satisfied by the hypergeometric Lauricella function. The straightforward path is to compute the first and second derivatives directly from the definition 
\eqref{serie lauricella}, apply Pochhammer symbol identities, and construct the PDE it must satisfy. Indeed,  
\begin{eqnarray}
    \left(\sum_{k=1}^n \xi_k \partial_{\xi_k}\partial_{\xi_l}+(c-i\xi_l)\partial_{\xi_l}-ib_l\right)\Phi^{(n)}_2\left(\textbf{b} ; c ; i\boldsymbol{\xi}\right)=0.
\end{eqnarray}
An interesting set of differential equations satisfied by the confluent Lauricella function follows from its common-shift property in the variables $\xi_i$. To make this structure more transparent, we employ the Dirichlet distribution representation of the Lauricella function discussed in Appendix \ref{Dirichlet distributions}. This representation makes the underlying simplex structure manifest. Indeed, the confluent Lauricella function can be written as \eqref{Lauricella Dirichlet}
\begin{equation}
    \Phi_2^{(n)}\left(\textbf{b} ; c ; i\boldsymbol{\xi}\right)= \langle e^{i\sum_k y_k \xi_k} \rangle_{\textrm{D}},
\end{equation}
where $\left\langle\cdot\right\rangle_{\textrm{D}}$ denotes the expectation value over the Dirichlet measure \eqref{Dirichlet measure}. Therefore, under the common shift $\xi_k \to \xi_k -i\rho$,
\begin{equation}
    \begin{aligned}
         \Phi_2^{(n)}\left(\textbf{b} ; c ; i\boldsymbol{\xi}+\rho\right)&= \langle e^{\rho \sum_k y_k }e^{i\sum_k y_k \xi_k} \rangle_{\textrm{D}},\\
         &=e^{\rho}\Phi_2^{(n)}\left(\textbf{b} ; c ; i\boldsymbol{\xi}\right),
    \end{aligned}  
\end{equation}
since the $y_i$ variables satisfy the simplex constraint $\sum_i y_i=1$. 
This shift property implies that one of the Lauricella variables $\xi_k$ is redundant up to an overall exponential factor. By choosing the common shift parameter $\rho$ appropriately, for instance $\rho=-i\xi_n$, one can set one argument to zero and rewrite the function in terms of only $(n-1)$ independent differences $(\xi_k-\xi_n)$,
\begin{equation}
    \Phi_2^{(n)}\left(\mathbf{b} ; c ; i \xi_1, \ldots, i \xi_n\right)=e^{i \xi_n} \Phi_2^{(n)}\left(\mathbf{b} ; c ; i\left(\xi_1-\xi_n\right), \ldots, i\left(\xi_{n-1}-\xi_n\right), 0\right).
\end{equation}
Lastly, we note that differentiating the shift relation with respect to $\rho$ provides a direct differential constraint on the Lauricella hypergeometric function. Since $\rho$ shifts all arguments simultaneously, the derivative with respect to it is equivalent to the sum of derivatives with respect to the individual arguments
\begin{equation}
    \frac{d}{d\rho}=-i\sum_{k=1}^{n}\frac{\partial}{\partial\xi_{k}}.
\end{equation}
Evaluating at $\rho=0$ therefore yields the first-order relation
\begin{equation}
    L\Phi^{(n)}_2=\left(\sum_{k=1}^n \partial_{\xi_k}-i \right)\Phi^{(n)}_2=0.
\end{equation}
Thus, the common-shift property generates an infinite hierarchy of differential relations, $L^{m} \Phi^{(n)}_2=0,$ for $m=1, 2,\cdots$, although all higher-order relations ultimately follow from the first-order constraint. Whether this hierarchy admits a direct interpretation in celestial holography remains an interesting open question.

\subsection{ MHV gravitons, Witten contact diagrams and Liouville correlators}

In the following, we remain in the four-dimensional case where the boundary theory reduces to a two-dimensional (celestial) CFT. In this setup, a direct connection can be established between gluon \cite{Stieberger:2022zyk, Stieberger:2023fju, Giribet:2024vnk, Melton:2024akx} and graviton amplitudes \cite{Mol:2024etg, Mol:2024qct} and the correlation functions of Liouville field theory.  To make this connection manifest, it is necessary to work in what is known as the Klein signature or Klein space \cite{Melton:2023bjw, Atanasov:2021oyu, Bhattacharjee:2021mdc}.

It is well known that Minkowski spacetime $\mathbb{R}^{1,3}$ admits a hyperbolic foliation naturally adapted to its light-cone structure: the region inside the light cone is foliated by Euclidean anti-de Sitter ($EAdS$) hypersurfaces, whereas the region outside the light cone is foliated by de Sitter ($dS$) hypersurfaces, see for instance \cite{deBoer:2003vf}. In Klein space, with split signature $\mathbb{R}^{2,2}$, the situation is particularly symmetric: upon excising the light cone, both the timelike ($\widehat{x}_+$) and spacelike ($\widehat{x}_-$) wedges can be foliated by Lorentzian $\mathrm{AdS}_3/\mathbb{Z}$ slices, with the roles of the timelike and spacelike cycles interchanged between the two regions \cite{Melton:2023bjw, Atanasov:2021oyu, Bhattacharjee:2021mdc}.  For further details, see Appendix \ref{The Klein space}.

For the purposes of this work, it suffices to note that the volume element in Klein space written in coordinates \eqref{globalAdS} splits into two contributions, one for each region, 
\begin{equation}
    \int_{\mathbb{R}^{2, 2}} d^{4}X=\int_{0}^{\infty} d\tau\,\tau^{3}\left(\int_{\widehat{x}^2_-=1} d^3 \widehat{x}_-+\int_{\widehat{x}^2_+=-1} d^3 \widehat{x}_+ \right).
\end{equation}
With this choice, the two integrals over the hyperboloids ($AdS_3/\mathbb{Z}$) $\widehat{x}^2_-=1$ and $\widehat{x}^2_+=-1$  are related by reflection, $\bar{z}_i \to -\bar{z}_i $, as can be seen from \eqref{barz to -barz}. Therefore, it is sufficient to evaluate just one of them. Using this parametrization, the variables $\xi_i$ in the Lauricella hypergeometric function in \eqref{MHV celestial 4} are replaced according to $\xi_i\to \tau \eta_i\widehat{x}_{\pm}\cdot \widehat{q}_i(z_i, \bar{z}_i),$ where $\widehat{q}_i$ is defined so as to satisfy \eqref{barz to -barz}.  Then, by rewriting the Lauricella  function as a series, and introducing a regulator $e^{-\varepsilon\tau},$ with $\varepsilon>0$, the integral over the variable $\tau$ can be performed
\begin{equation}\label{integral tau}
    \begin{aligned}
        \int_{0}^{\infty} d\tau\,\tau^{3}e^{-\varepsilon\tau}\Phi^{(n)}_2&=\sum_{m_1, \cdots, m_n=0}^{\infty} \left(\int_{0}^{\infty} d\tau\,\tau^{3 +\sum_{k=1}^n m_k}e^{-\varepsilon\tau}\right)\frac{\prod_{k=1}^{n}(\gamma_k)_{m_k}}{\left(\sum_{k=1}^n \gamma_k \right)_{\sum_{k=1}^n m_k}}\prod_{k=1}^n \frac{(i \eta_k\widehat{x}\cdot \widehat{q}_k)^{m_k}}{m_{k}!},\\
    &=\frac{\Gamma(4)}{\varepsilon^{ 4}}\sum_{m_1, \cdots, m_n=0}^{\infty} \frac{\left( 4\right)_{\sum_{k=1}^n m_k}\prod_{k=1}^{n}(\gamma_k)_{m_k}}{\left(2+\sum_{k=1}^n\Delta_k\right)_{\sum_{k=1}^n m_k}}\prod_{k=1}^n \frac{1}{m_{k}!}\left(\frac{i \eta_k\widehat{x}\cdot \widehat{q}_k}{\varepsilon}\right)^{m_k},
    \end{aligned}
\end{equation}
where in the second step we used the definition of the Gamma function and the property of the Pochhammer symbol, $\Gamma\left( 4+\sum_{k=1}^n m_k\right)=\Gamma(4)\left( 4\right)_{\sum_{k=1}^n m_k}$. Before taking the regulator limit $\varepsilon\to0$ and the $\delta(\lambda)$ constraint, it is worth noting that a new member of the Lauricella family of hypergeometric functions can be recognized, namely $F_{D}^{(n)}$. Indeed, from \eqref{integral tau}
\begin{equation}
  F_D^{(n)}\left(a; b_1, \ldots, b_n ; c ; x_1, \ldots, x_n\right)=\!\sum_{m_1, \ldots, m_n=0}^{\infty} \!\frac{(a)_{m_1+\cdots+m_n}\prod_{j=1}^n\left(b_j\right)_{m_j}}{(c)_{m_1+\cdots+m_n}}\prod_{k=1}^n \frac{x_k^{m_k}}{m_{k}!},
\end{equation}
with
\begin{equation}
 \begin{aligned}   
a=4,\qquad b_k=\gamma_k,  \qquad c=2+\sum_{i=1}^{n}\Delta_i,
\qquad
x=\left(i\frac{\eta_1\widehat{x}\cdot \widehat{q}_1}{\varepsilon},\dots,  i\frac{\eta_n\widehat{x}\cdot \widehat{q}_n}{\varepsilon}\right).
 \end{aligned}
\end{equation}
Hypergeometric functions belonging to the Lauricella family have appeared previously in different gravitational contexts. For instance, in \cite{Paulos:2011ie, Nandan:2011wc}, the Lauricella functions arise in the Mellin-space Feynman rules for scalar Witten diagrams in AdS. More precisely, the vertex factor associated with a bulk interaction of the form $\phi^n$ can be expressed in terms of the multivariable Lauricella function. Related structures also appear in momentum-space CFT: in \cite{Coriano:2019sth,Coriano:2020ccb}, Lauricella functions arise in momentum-space CFT as hypergeometric solutions of the Ward identities of special conformal transformations for scalar four-point functions, particularly in the asymptotic kinematic regime with large $s, t$ and fixed $-t/s$.

Using the constraint \eqref{c constraint}, $c=2+\sum_{k=1}^n \Delta_k\stackrel{\delta}{=}4$, it follows that $a=c$, yielding
\begin{equation}
    \begin{aligned}
         F_D^{(n)}\left(4; b_1, \ldots, b_n ; 4 ; x_1, \ldots, x_n\right)\stackrel{\delta}{=}& \prod_{k=1}^n \left(\sum_{m_k=0}^{\infty}\frac{(\gamma_k)_{m_k}}{m_{k}!}\left(\frac{i \eta_k\widehat{x}\cdot \widehat{q}_k}{\varepsilon}\right)^{m_k}\right) ,\\
         \stackrel{\delta}{=}&\;\varepsilon^{4}\prod_{k=1}^n \left(\varepsilon-i \eta_k\widehat{x}\cdot \widehat{q}_k\right)^{-\gamma_k},
    \end{aligned}
\end{equation}
where we interchanged the sum and the product and used the generalized binomial expansion. The $\varepsilon^4$ factor precisely compensates for the divergence arising from \eqref{integral tau}. Consequently, the regulator limit $\varepsilon\to0^+$ is well defined. Returning to the integral \eqref{integral tau}, we obtain
\begin{equation}\label{integral tau 2}
    \begin{aligned}
        \int_{0}^{\infty} d\tau\,\tau^{3}e^{-\varepsilon\tau}\Phi^{(n)}_2&\stackrel{\delta}{=}\Gamma(4)\prod_{k=1}^n \left(\varepsilon-i \eta_k\widehat{x}\cdot \widehat{q}_k\right)^{-\gamma_k}.
    \end{aligned}
\end{equation}
Hence, once we move to Klein space and integrate along the leaves $\tau$, the celestial MHV graviton amplitude \eqref{MHV celestial 4} reads
\begin{equation}\label{Mellin MHV Witten}
\begin{aligned}
     \widetilde{\mathcal{M}}_{n}(1^- 2^- 3^+\cdots n^+)&=\left( \frac{\kappa_d}{2}\right)^{n-2}\delta\left( \sum_{j=1}^{n}\lambda_j\right)Z_n^{(12\cdots n)}\left[\sum_{R}\left(\prod_{j=4}^{n-1} C_{j r_j}\right)\left(\prod_{k=1}^{n}\Gamma(\gamma_k)\right)\right.\\
     &\times\left.\left(\int\limits_{AdS_3/\mathbb{Z}}  \frac{d^3 \widehat{x}}{(2 \pi)^3} \prod_{k=1}^n \left(\varepsilon-i \eta_k\widehat{x}\cdot \widehat{q}_k\right)^{-\gamma_k}+(\bar{z}\to-\bar{z})\right)\right]+\mathcal{P}(34\cdots n).
\end{aligned}  
\end{equation}
In the second line, the integral can be recognized as a contact Witten diagram. More precisely, it has the form of an $n$-point contact diagram on Lorentzian $AdS_3/\mathbb{Z}$, with external conformal weights determined by the parameters $\gamma_k$ and with bulk-to-boundary propagator
\begin{equation}\label{Propagator K}
   G_{\gamma_k}(\widehat{x}; z_k, \bar{z}_k)=\left(\frac{1}{\varepsilon-i\eta_k\widehat{x}\cdot \widehat{q}_k}\right)^{\gamma_k}.
\end{equation}
In Appendix \ref{Witten contact diagrams and Liouville correlators}, we show that upon analytically continuing to Euclidean signature, the above bulk-to-boundary propagator reduces to the standard form.

Finally, as shown in Appendix \ref{Witten contact diagrams and Liouville correlators}, we can establish a connection with Liouville theory. In particular, an $n$-point contact Witten diagram in $AdS_3$ can be recast as an $n$-point correlation function of light vertex operators in the semiclassical limit ($b\to 0$) of Liouville field theory \eqref{Witten-Liouville}
\begin{equation}
    \int\limits_{AdS_3/\mathbb{Z}} d^3\widehat{x}\prod_{k=1}^n  G_{\gamma_k}(\widehat{x}; z_k, \bar{z}_k)=\frac{\mathcal{N}^{-1}_b }{2 \pi^2 } \left(\prod_{k=1}^n e^{\frac{i\pi}{2}(1-\eta_k) \gamma_k}\right)\left\langle\prod_{j=1}^n V_{b \gamma_j/2}\left(z_j, \bar{z}_j\right)\right\rangle,
\end{equation}
with $\mathcal{N}_b$ a prefactor defined in Eq. \eqref{N def}, and where we have also used the identity $\eta_i=e^{-\frac{i\pi}{2}(1-\eta_i)}$. Finally, the celestial MHV graviton amplitude \eqref{Mellin MHV Witten} 
\begin{equation}\label{MHV celestial Liouville}
\begin{aligned}
     \widetilde{\mathcal{M}}_{n}(1^- 2^- 3^+\cdots n^+)&=\left( \frac{\kappa_d}{2}\right)^{n-2}\tilde{\mathcal{N}}^{-1}_b\delta\left( \sum_{j=1}^{n}\lambda_j\right)Z_n^{(12\cdots n)}\left[\sum_{R}\left(\prod_{j=4}^{n-1} C_{j r_j}\right)\right.\\
    &\times\left.\left(\left\langle\prod_{j=1}^n e^{\frac{i\pi}{2}(1-\eta_j)\gamma_j}\Gamma(\gamma_j)V_{b \gamma_j/2}\left(z_j, \bar{z}_j\right)\right\rangle+(\bar{z}\to-\bar{z})\right)\right]+\mathcal{P}(34\cdots n).
\end{aligned}  
\end{equation}
All remaining numerical factors have been absorbed into $\tilde{\mathcal{N}}^{-1}_b.$ It is worth comparing this result with the construction presented by Mol \cite{Mol:2024etg}, where MHV celestial graviton amplitudes are also related to semiclassical Liouville correlators. In particular, both approaches establish a connection between the bulk-to-boundary propagator integrals and Liouville theory, although their respective constructions and matter content differ.

The dependence on the celestial coordinates $z_i$ and $\bar z_i$ can be further organized in terms of two-dimensional current-algebra structures. In particular, it has been shown that the holomorphic Parke–Taylor factors appearing in MHV amplitudes can be reproduced by correlation functions of level-one Kac-Moody currents \cite{Stieberger:2022zyk, Stieberger:2023fju,Melton:2024akx}, while the remaining kinematic dependence can be incorporated through additional auxiliary fields and operator insertions \cite{Mol:2024etg}.

\section{Conclusions}

In this work, motivated by the hidden conformal symmetry identified by Loebbert, Mojaza, and Plefka \cite{Loebbert:2018xce} in tree-level graviton scattering amplitudes, we have investigated the celestial interpretation of the associated dilatation symmetry.  Starting from the universal homogeneity of gravitational amplitudes, we have shown that the Mellin transform over the overall energy scale imposes a distributional constraint on the sum of celestial conformal dimensions. In particular, the condition $\sum_{i=1}^n \operatorname{Re}\Delta_i=d-2$ reproduces the total conformal weight required by momentum-space dilatation invariance, without requiring an identification between the individual celestial dimensions and the momentum-space conformal weights.

To investigate the energy dependence of gravitational amplitudes systematically, we introduced a general cubic-graph decomposition together with Mellin–Barnes representations of the internal propagators. This construction allows the dependence on the external energies to be factorized into monomial contributions, whose exponents satisfy a universal homogeneity relation independently of the chosen cubic representation. By subsequently performing the celestial Mellin transform, we obtained a multivariate confluent Lauricella representation of tree-level graviton amplitudes in arbitrary spacetime dimensions.

In four dimensions, the spinor-helicity formalism allows this construction to be made more explicit in the MHV sector. We obtained a finite combinatorial expansion of the external-energy dependence and identified its corresponding Lauricella representation. The resulting hypergeometric function exhibits a common-shift property, reflecting the underlying simplex constraint and reducing the number of independent kinematic arguments. These properties provide additional structure for the analysis of celestial graviton amplitudes and their differential equations. We also explored the relation between the celestial amplitudes, contact Witten diagrams in $AdS_3$, and semiclassical Liouville correlation functions. Upon analytic continuation to Klein space, the hyperbolic foliation provides a natural geometric representation of the relative-energy integrals. This establishes a connection between the analytic structure of celestial graviton amplitudes and semiclassical two-dimensional conformal field theory.

Several questions remain open. In particular, it would be interesting to establish the conjectured factorization of the general $n$-point kinematic numerators and to investigate the realization of special conformal transformations in the celestial framework. Addressing these questions may provide further insight into the relation between momentum-space conformal symmetry, celestial amplitudes, and the underlying structure of gravitational scattering.

\section*{Acknowledgments}

We would like specially thank Gaston Giribet for kindly revising the draft and for his very useful comments.  Y.P.C. is supported by Beca Doctorado Nacional (ANID) 2024 Scholarship N$^{\circ}$ 21242359. F.R. is supported by FONDECYT grants 1262618 and 1230853. F.R. also thanks the Abdus Salam International Centre for Theoretical Physics (ICTP) Trieste for hospitality and financial support through its Associates Programme.

The authors acknowledge the use of ChatGPT (OpenAI) for language editing and assistance with consistency checks. All suggestions were critically evaluated, and the authors take full responsibility for the content of this work.

\appendix

\section{Degree of homogeneity}\label{Degree of Homogeneity}

The degree of homogeneity in the momenta of tree-level graviton amplitudes, independent of the number of external particles, can be deduced easily from the Einstein–Hilbert action and by topological considerations.

To obtain the Feynman rules for gravitons, we start from the Einstein–Hilbert action, expand the metric around flat spacetime, and identify the interaction vertices order by order in the perturbative expansion; considering fluctuations around flat space, $g_{\mu \nu}=\eta_{\mu \nu}+\kappa_d h_{\mu \nu}$, the Einstein–Hilbert action reads (symbolically)
\begin{eqnarray}\label{EH action}
    \hspace{-0.5cm}I_{\textrm{EH}}&=&\!\frac{1}{2\kappa_d^{2}}\int\! d^{d}x\sqrt{-g}R,\notag\\
    &\sim& \int\! d^{d}x\left( a_{1}\partial h \partial h+a_{2}\kappa_d h\partial h\partial h+a_{3} \kappa_d^{2}h h \partial h\partial h+\cdots a_{n}\kappa_d^{n-2}h^{n-2}\partial h\partial h+\cdots\right).
\end{eqnarray}
Unlike the case of gluons, the graviton action contains an infinite series of interaction terms, allowing for vertices with an arbitrary number of external gravitons. We denote these vertices by $V_n$. 

As we can see from the expansion \eqref{EH action}, every graviton vertex carries a dependence on the momentum squared, due to the derivatives, as $V_{n}\sim \kappa_d^{n-2}h^{n-2}\partial h\partial h\sim \mathcal{O}(k^{2})$. The internal lines (propagators) have a dependence $\mathcal{O}(k^{-2}),$ as usual. The other ingredient is the following: for a connected graph, Euler's theorem states that $V-I+L=1$, where $V$ is the total number of vertices, $I$ is the total number of internal lines (propagators), and $L$ the total number of loops. In the tree-level case, for gravitons
\begin{eqnarray}\label{euler th disk}
    I_n=\sum_{k=1}^n V_k-1.
\end{eqnarray}
Under the rescaling $k_{i}\rightarrow \lambda k_{i}$, the n-graviton amplitude satisfies
\begin{equation}
    M_{n}(\lambda k_{1},\cdots,\lambda k_{n})=\lambda^{\widehat{\delta}}M_{n}(k_{1},\cdots, k_{n}),
\end{equation}
meanwhile
\begin{eqnarray}
    \widehat{\delta}&=&2\sum_{k=1}^n V_k-2I_n=2,
\end{eqnarray}
where Euler's theorem \eqref{euler th disk} was used.

Another topological relation follows from counting the legs attached to the interaction vertices. A vertex involving $n$ gravitons has $n$ legs, while each internal propagator connects two vertices and therefore accounts for two legs. The total number of legs can then be counted in two equivalent ways. Counting the contributions from all interaction vertices gives $3V_{3}+4V_{4}+\cdots+nV_{n}$. Alternatively, each internal propagator contributes two legs, while each of the $n$ external lines contributes one, giving $2I+n$. Equating these two expressions, we obtain
\begin{equation}\label{legs number}
3V_{3}+4V_{4}+\cdots+nV_{n}=2I+n.    
\end{equation}
This relation holds for any connected graviton diagram, independently of the number of loops.

\section{Tree-level cubic decomposition and Weinberg’s soft theorem }\label{WeinbergAppendix}
 
Let us start with the simplest non-vanishing case, namely the $n=4$ graviton amplitude in $d$ dimensions. The $\delta-$stripped four-graviton amplitude, up to irrelevant numerical factors, is
\begin{equation}\label{n=4 grav}
     M_4(1, 2, 3, 4)=\frac{4}{s t u}K\left(\left\{k_i, \epsilon_i^{\mu \nu}\right\}\right), 
\end{equation}
where the kinematic factor $K\left(\left\{k_i, \epsilon_i^{\mu \nu}\right\}\right)$ is constructed from several contractions among the momenta $\{k_i\}$ and the polarizations of the external gravitons, $\varepsilon^{\mu \nu}_i=\epsilon^{\mu }_i\epsilon^{\nu}_i$, and takes the form \cite{Sannan:1986tz}
\begin{equation}
    \begin{aligned}
K\left(\left\{k_i, \epsilon_i^{\mu \nu}\right\}\right)& =\left[-\frac{1}{4}\left(s t \epsilon_1 \cdot \epsilon_3 \epsilon_2 \cdot \epsilon_4+s u \epsilon_2 \cdot \epsilon_3 \epsilon_1 \cdot \epsilon_4+t u \epsilon_1 \cdot \epsilon_2 \epsilon_3 \cdot \epsilon_4\right)\right. \\
& +\frac{1}{2} s\left(\epsilon_1 \cdot k_4 \epsilon_3 \cdot k_2 \epsilon_2 \cdot \epsilon_4+\epsilon_2 \cdot k_3 \epsilon_4 \cdot k_1 \epsilon_1 \cdot \epsilon_3+\epsilon_1 \cdot k_3 \epsilon_4 \cdot k_2 \epsilon_2 \cdot \epsilon_3+\epsilon_2 \cdot k_4 \epsilon_3 \cdot k_1 \epsilon_1 \cdot \epsilon_4\right) \\
& +\frac{1}{2} t\left(\epsilon_2 \cdot k_1 \epsilon_4 \cdot k_3 \epsilon_3 \cdot \epsilon_1+\epsilon_3 \cdot k_4 \epsilon_1 \cdot k_2 \epsilon_2 \cdot \epsilon_4+\epsilon_2 \cdot k_4 \epsilon_1 \cdot k_3 \epsilon_3 \cdot \epsilon_4+\epsilon_3 \cdot k_1 \epsilon_4 \cdot k_2 \epsilon_2 \cdot \epsilon_1\right) \\
&\left. +\frac{1}{2} u\left(\epsilon_1 \cdot k_2 \epsilon_4 \cdot k_3 \epsilon_3 \cdot \epsilon_2+\epsilon_3 \cdot k_4 \epsilon_2 \cdot k_1 \epsilon_1 \cdot \epsilon_4+\epsilon_1 \cdot k_4 \epsilon_2 \cdot k_3 \epsilon_3 \cdot \epsilon_4+\epsilon_3 \cdot k_2 \epsilon_4 \cdot k_1 \epsilon_1 \cdot \epsilon_2\right)\right]^2,
\end{aligned}
\end{equation}
and $s\equiv s_{12} ,\, t\equiv s_{23},$ and $ u\equiv s_{13} $ are the Mandelstam variables \eqref{Mandelstam}. Since gravitons are massless, momentum conservation implies that $s+t+u=0$.  Geometrically, this relation restricts the kinematics to a two-dimensional plane in the Mandelstam space $(s,t,u)$, leaving only two independent invariants. These invariants can be parametrized in terms of the center-of-mass energy and the scattering angle.

The four-graviton amplitude \eqref{n=4 grav} receives contributions from exchange diagrams in the $s$, $t$, and $u$ channels, together with local contact interactions. The latter can be absorbed into the kinematic numerators of cubic diagrams by multiplying and dividing the corresponding contact contributions by suitable propagator invariants. This procedure is not unique, reflecting the freedom to redistribute local terms among different cubic graphs without modifying the full amplitude. Consequently, the four-graviton amplitude can be expressed entirely in terms of cubic diagrams as
\begin{equation}\label{n=4 s t u}
    M_4(1, 2, 3, 4)=\frac{N_{4, s}}{s}+\frac{N_{4, t}}{t}+\frac{N_{4, u}}{u}.
\end{equation}
Here, the kinematic factors $N_{4, s}, N_{4, t}$ and $N_{4, u}$ are sums of polynomials constructed from Lorentz scalars, according to \eqref{Lorentz invariance}. Here, we have distributed the contact term contributions equally among the three channels, $C_4 \rightarrow \frac{1}{3}\left(\frac{sC_4}{s}+ \frac{tC_4}{t}+ \frac{uC_4}{u}\right)$. For instance, displaying only a few representative terms, we obtain
\begin{equation}
    \begin{aligned}
N_{4, s}= & -\frac{2}{3}\left(k_1 \cdot k_2\right)^2\left(\epsilon_1 \cdot \epsilon_3\right)\left(\epsilon_1 \cdot \epsilon_4\right)\left(\epsilon_2 \cdot \epsilon_3\right)\left(\epsilon_2 \cdot \epsilon_4\right) \\
& +\cdots-2\left(k_1 \cdot k_3\right)\left(\epsilon_1 \cdot \epsilon_2\right)^2\left(\epsilon_3 \cdot \epsilon_4\right)\left(\epsilon_3 \cdot k_2\right)\left(\epsilon_4 \cdot k_1\right) \\
& +\cdots+\left(\epsilon_2 \cdot \epsilon_4\right)^2\left(\epsilon_1 \cdot k_2\right)^2\left(\epsilon_3 \cdot k_4\right)^2+\cdots .
\end{aligned}
\end{equation}
In total, this expression contains 60 terms. However, this number is not unique, as gauge conditions, momentum conservation and on-shell identities can be used to rearrange and modify the expression. Equation \eqref{n=4 s t u} provides the simplest nontrivial example of the general cubic decomposition \eqref{cubic decomposition}.

As discussed in Section \ref{Scattering amplitudes of gravitons in momentum basis}, the kinematic numerators $N_{n, g}$ can be expanded in terms of the external energies according to Eq. \eqref{N kinematic factor }
\begin{equation}
    N_{4, g}=\sum_{\alpha}D_{g, \alpha}(q, \epsilon)\prod_{i=1}^4\omega_i^{p_i^{(\alpha)}}.  
\end{equation}

Although the chosen representation of $N_{4, s}$ contains 60 algebraic terms, several of them share the same dependence on the external energies. After substituting $k_i^\mu=\eta_i\omega_i q_i^\mu$ and collecting terms with identical energy powers, the numerator can be organized into 19 distinct monomials. The corresponding exponent vectors, $p^{(\alpha)}=(p_1^{(\alpha)},p_2^{(\alpha)},p_3^{(\alpha)},p_4^{(\alpha)})$, for $\alpha=1,\ldots,19$, are listed in Table \ref{tab:Ns-exponents}.

\begin{table}[ht]
\centering
\begin{tabular}{|c|c|@{\quad}c|c|}
\hline
$\alpha$ & $p^{(\alpha)}$ & $\alpha$ & $p^{(\alpha)}$ \\
\hline
1  & $(2,2,0,0)$ & 11 & $(1,1,0,2)$ \\
2  & $(2,1,1,0)$ & 12 & $(1,0,2,1)$ \\
3  & $(2,1,0,1)$ & 13 & $(1,0,1,2)$ \\
4  & $(2,0,2,0)$ & 14 & $(0,2,2,0)$ \\
5  & $(2,0,1,1)$ & 15 & $(0,2,1,1)$ \\
6  & $(2,0,0,2)$ & 16 & $(0,2,0,2)$ \\
7  & $(1,2,1,0)$ & 17 & $(0,1,2,1)$ \\
8  & $(1,2,0,1)$ & 18 & $(0,1,1,2)$ \\
9  & $(1,1,2,0)$ & 19 & $(0,0,2,2)$ \\
10 & $(1,1,1,1)$ &    &             \\
\hline
\end{tabular}
\caption{Exponent vectors $p^{(\alpha)}=(p_1^{(\alpha)},p_2^{(\alpha)},p_3^{(\alpha)},p_4^{(\alpha)})$ for $N_{4, s}$.}
\label{tab:Ns-exponents}
\end{table}

For illustrative purposes, we explicitly present the 12th term in the expansion, for which according to Table \ref{tab:Ns-exponents},
\begin{equation}
    N_{4, s}=\cdots + D_{s, 12}(q, \epsilon)\,\omega_1^{1}\omega_2^{0}\omega_3^{2}\omega_4^{1}+\cdots,  
\end{equation}
where
\begin{align}
D_{s,12}(q, \epsilon)
={}&
-2\eta_1\eta_3^2\eta_4\, (q_1 \cdot q_3)
(\epsilon_1\cdot \epsilon_2)
(\epsilon_1\cdot q_4)
(\epsilon_2\cdot q_3)
(\epsilon_3\cdot \epsilon_4)^2
\nonumber\\
&-2\eta_1\eta_3^2\eta_4\,
(\epsilon_1\cdot \epsilon_3)
(\epsilon_1\cdot q_4)
(\epsilon_2\cdot q_1)
(\epsilon_2\cdot q_3)
(\epsilon_3\cdot \epsilon_4)
(\epsilon_4\cdot q_3)
\nonumber\\
&+2\eta_1\eta_3^2\eta_4\,
(\epsilon_1\cdot \epsilon_3)
(\epsilon_1\cdot q_3)
(\epsilon_2\cdot q_1)
(\epsilon_2\cdot q_4)
(\epsilon_3\cdot \epsilon_4)
(\epsilon_4\cdot q_3).
\end{align}
The remaining coefficients can be obtained analogously by collecting terms with the same energy dependence.

We now investigate the behavior of the cubic decomposition of graviton tree-level amplitudes in the soft limit of one of the external gravitons, focusing on the leading-order behavior predicted by Weinberg's soft graviton theorem. Let us consider, for instance, the limit in which the second graviton becomes soft, $\omega_2\equiv \varepsilon \to 0$. Two points must be taken into consideration. First, using momentum conservation and the massless on-shell conditions, the Mandelstam invariants can be expressed as
\begin{equation}
    s=\varepsilon (2 k_{1}\cdot q_2),\qquad t=\varepsilon (2 k_{3}\cdot q_2),\qquad u=\varepsilon (2 k_{4}\cdot q_2),
\end{equation}
where, for simplicity, we have set $\eta_2=-1.$ On the other hand, the kinematic numerators $N_{4, s}, N_{4, t}, N_{4, u}$ also depend on the soft energy, with expansions terminating at quadratic order,
\begin{equation}\label{N0 expand n=4}
    N_{n, g}=N_{n, g}^{(0)}+\varepsilon N_{n, g}^{(1)}+\varepsilon^2 N_{n, g}^{(2)}.
\end{equation}
Thus, substituting these two ingredients into the amplitude \eqref{n=4 s t u}, we obtain
\begin{equation}
    M_4(1, 2, 3, 4)\stackrel{\varepsilon\to 0}{=}\frac{1}{\varepsilon}M_4^{(0)}+ M_4^{(1)}+\varepsilon M_4^{(2)}.
\end{equation}
In particular, the leading-order contribution is given by
\begin{eqnarray}
     M_4^{(0)}=\frac{N_{4, s}^{(0)}}{2 k_{1}\cdot q_2}+\frac{N_{4, t}^{(0)}}{2 k_{3}\cdot q_2}+\frac{N_{4, u}^{(0)}}{2 k_{4}\cdot q_2},
\end{eqnarray}
with
\begin{equation}
\begin{aligned}
N_{4, s}^{(0)}=&\;
(\epsilon_1\cdot \epsilon_3)^2
(\epsilon_2\cdot k_1)^2
(\epsilon_4\cdot k_3)^2
-2\,
(\epsilon_1\cdot \epsilon_3)
(\epsilon_3\cdot \epsilon_4)
(\epsilon_4\cdot k_3)
(\epsilon_2\cdot k_1)
(\epsilon_2\cdot k_3)
(\epsilon_1\cdot k_4)
\\
&+
(\epsilon_3\cdot \epsilon_4)^2
(\epsilon_2\cdot k_3)^2
(\epsilon_1\cdot k_4)^2
+2\,
(\epsilon_1\cdot \epsilon_3)
(\epsilon_3\cdot \epsilon_4)
(\epsilon_4\cdot k_3)
(\epsilon_2\cdot k_1)
(\epsilon_1\cdot k_3)
(\epsilon_2\cdot k_4)
\\
&-2\,
(\epsilon_3\cdot \epsilon_4)^2
(\epsilon_1\cdot k_3)
(\epsilon_2\cdot k_3)
(\epsilon_1\cdot k_4)
(\epsilon_2\cdot k_4)
+
(\epsilon_3\cdot \epsilon_4)^2
(\epsilon_1\cdot k_3)^2
(\epsilon_2\cdot k_4)^2
\\
&-2\,
(\epsilon_1\cdot \epsilon_3)
(\epsilon_1\cdot \epsilon_4)
(\epsilon_2\cdot k_1)^2
(\epsilon_4\cdot k_3)
(\epsilon_3\cdot k_4)
\\
&-2\,
(\epsilon_1\cdot \epsilon_4)
(\epsilon_3\cdot \epsilon_4)
(\epsilon_2\cdot k_1)
(\epsilon_1\cdot k_3)
(\epsilon_2\cdot k_4)
(\epsilon_3\cdot k_4)
+
(\epsilon_1\cdot \epsilon_4)^2
(\epsilon_2\cdot k_1)^2
(\epsilon_3\cdot k_4)^2\\
&+2\,
(\epsilon_1\cdot \epsilon_4)
(\epsilon_3\cdot \epsilon_4)
(\epsilon_2\cdot k_1)
(\epsilon_2\cdot k_3)
(\epsilon_1\cdot k_4)
(\epsilon_3\cdot k_4),
\end{aligned}
\end{equation}
\begin{equation}
\begin{aligned}
N_{4, t}^{(0)}=&\;
(\epsilon_1\cdot \epsilon_3)^2
(\epsilon_2\cdot k_3)^2
(\epsilon_4\cdot k_1)^2-2\,
(\epsilon_1\cdot \epsilon_3)
(\epsilon_3\cdot \epsilon_4)
(\epsilon_4\cdot k_1)
(\epsilon_2\cdot k_3)^2
(\epsilon_1\cdot k_4)
\\
&+
(\epsilon_3\cdot \epsilon_4)^2
(\epsilon_2\cdot k_3)^2
(\epsilon_1\cdot k_4)^2
+2\,
(\epsilon_1\cdot \epsilon_3)
(\epsilon_1\cdot \epsilon_4)
(\epsilon_3\cdot k_1)
(\epsilon_4\cdot k_1)
(\epsilon_2\cdot k_3)
(\epsilon_2\cdot k_4)
\\
&-2\,
(\epsilon_1\cdot \epsilon_4)
(\epsilon_3\cdot \epsilon_4)
(\epsilon_3\cdot k_1)
(\epsilon_2\cdot k_3)
(\epsilon_1\cdot k_4)
(\epsilon_2\cdot k_4)
+
(\epsilon_1\cdot \epsilon_4)^2
(\epsilon_3\cdot k_1)^2
(\epsilon_2\cdot k_4)^2
\\
&-2\,
(\epsilon_1\cdot \epsilon_3)
(\epsilon_1\cdot \epsilon_4)
(\epsilon_2\cdot k_1)
(\epsilon_4\cdot k_1)
(\epsilon_2\cdot k_3)
(\epsilon_3\cdot k_4)+
(\epsilon_1\cdot \epsilon_4)^2
(\epsilon_2\cdot k_1)^2
(\epsilon_3\cdot k_4)^2 
\\
&+2\,
(\epsilon_1\cdot \epsilon_4)
(\epsilon_3\cdot \epsilon_4)
(\epsilon_2\cdot k_1)
(\epsilon_2\cdot k_3)
(\epsilon_1\cdot k_4)
(\epsilon_3\cdot k_4)
\\
&-2\,
(\epsilon_1\cdot \epsilon_4)^2
(\epsilon_2\cdot k_1)
(\epsilon_3\cdot k_1)
(\epsilon_2\cdot k_4)
(\epsilon_3\cdot k_4),
\end{aligned}
\end{equation}
\begin{equation}
\begin{aligned}
N_{4, u}^{(0)}=&\;
(\epsilon_1\cdot \epsilon_3)^2
(\epsilon_2\cdot k_3)^2
(\epsilon_4\cdot k_1)^2
-2\,
(\epsilon_1\cdot \epsilon_3)^2
(\epsilon_2\cdot k_1)
(\epsilon_2\cdot k_3)
(\epsilon_4\cdot k_1)
(\epsilon_4\cdot k_3)
\\
&+
(\epsilon_1\cdot \epsilon_3)^2
(\epsilon_2\cdot k_1)^2
(\epsilon_4\cdot k_3)^2
+2\,
(\epsilon_1\cdot \epsilon_3)
(\epsilon_1\cdot \epsilon_4)
(\epsilon_3\cdot k_1)
(\epsilon_4\cdot k_1)
(\epsilon_2\cdot k_3)
(\epsilon_2\cdot k_4)
\\
&-2\,
(\epsilon_1\cdot \epsilon_3)
(\epsilon_3\cdot \epsilon_4)
(\epsilon_1\cdot k_3)
(\epsilon_4\cdot k_1)
(\epsilon_2\cdot k_3)
(\epsilon_2\cdot k_4)+
(\epsilon_1\cdot \epsilon_4)^2
(\epsilon_3\cdot k_1)^2
(\epsilon_2\cdot k_4)^2
\\
&-2\,
(\epsilon_1\cdot \epsilon_3)
(\epsilon_1\cdot \epsilon_4)
(\epsilon_2\cdot k_1)
(\epsilon_3\cdot k_1)
(\epsilon_4\cdot k_3)
(\epsilon_2\cdot k_4)+
(\epsilon_3\cdot \epsilon_4)^2
(\epsilon_1\cdot k_3)^2
(\epsilon_2\cdot k_4)^2
\\
&+2\,
(\epsilon_1\cdot \epsilon_3)
(\epsilon_3\cdot \epsilon_4)
(\epsilon_2\cdot k_1)
(\epsilon_1\cdot k_3)
(\epsilon_4\cdot k_3)
(\epsilon_2\cdot k_4)
\\
&-2\,
(\epsilon_1\cdot \epsilon_4)
(\epsilon_3\cdot \epsilon_4)
(\epsilon_3\cdot k_1)
(\epsilon_1\cdot k_3)
(\epsilon_2\cdot k_4)^2.
\end{aligned}
\end{equation}
At leading order in the soft limit, the momentum-conserving delta function reduces to $\delta^{(d)}(k_1+k_3+k_4)$. Then, using the new momentum conservation, together with the transversality conditions, one can show that
\begin{equation}\label{soft de 4 a 3}
    \begin{aligned}
        N_{4, s}^{(0)}=&(\epsilon_2\cdot k_1)^2 M_3(1,3,4),\\
        N_{4, t}^{(0)}=&(\epsilon_2\cdot k_3)^2 M_3(1,3,4),\\
         N_{4, u}^{(0)}=&(\epsilon_2\cdot k_4)^2 M_3(1,3,4),
    \end{aligned}    
\end{equation}
where $M_3$ is the three-graviton amplitude
\begin{eqnarray}\label{three graviton A}
 M_3(i,j,k)= \left[(\epsilon_i\cdot \epsilon_k)(\epsilon_j\cdot k_i)+(\epsilon_i \cdot \epsilon_j)(\epsilon_k\cdot k_j)+(\epsilon_j\cdot \epsilon_k)(\epsilon_i\cdot k_k)\right]^2.
\end{eqnarray}
Therefore, combining all these results, we obtain, at leading order,
\begin{equation}
    M_4(1,2,3,4)\stackrel{\varepsilon\to 0}{=}\frac{1}{\varepsilon}\sum_{j=\{1, 3, 4\}} \frac{(\epsilon_2\cdot k_j)^2}{ 2k_{j}\cdot q_2} M_3(1,3,4),
\end{equation}
Weinberg's soft factor \cite{Weinberg:1964ew,Weinberg:1965nx}, as expected.

Before turning to the general case with $n>4$, it is instructive to briefly examine the five-graviton case to gain some intuition for \eqref{cubic decomposition}. In this case, there are $15$ different  cubic tree graphs, each with two internal propagators
\begin{equation}\label{Gamma 5}
    \begin{aligned}
        \Gamma_5^{(3)}=&\big\{(23)(45)|1, \quad(24)(35)| 1, \quad(25)(34) | 1, \quad ( 13)(45)|2,  \quad(14)(35)|2, \quad(15)(34)| 2\\
        &(12)(45)|3, \quad(14)(25)| 3, \quad(15)(24)|3, \quad (12)(35)|4, \quad(13)(25)| 4, \quad(15)(23)|4,\\
        &
        (12)(34)|5, \quad(13)(24)| 5, \quad(14)(23)| 5 \big\}.
    \end{aligned}
\end{equation}
The notation $(ab)(cd)|f$ denotes a five-point cubic tree graph $g$ in which the external legs $a$ and $b$ meet at one cubic vertex, while $c$ and $d$ meet at another. The two vertices are connected by internal propagators to a third cubic vertex, to which the remaining external leg $f$ is attached. The two internal propagators are labeled by  $(ab)$ and $(cd)$.  Therefore, for a given graph $(ab)(cd)|f$, the subsets of external legs lying on one side of the internal propagators are $L_1=\{a,b\}$ and $L_2=\{c,d\}$. Therefore,
\begin{equation}
    \prod_{e\in g} \frac{1}{P^2_{L_e}}=\frac{1}{P^2_{a b}P^2_{c d} }.
\end{equation}
It is worth mentioning that momentum conservation allows equivalent representations of a given propagator; for instance, $P^2_{a b}=P^2_{c d f}$. Although this freedom does not affect the amplitude, it may introduce ambiguities in the prescription developed here. We therefore fix the propagators associated with each graph $g\in\Gamma_n^{(3)}$ and do not use momentum conservation to rewrite them.

\begin{figure}[!ht]
    \centering
    \includegraphics[width=0.85\textwidth]{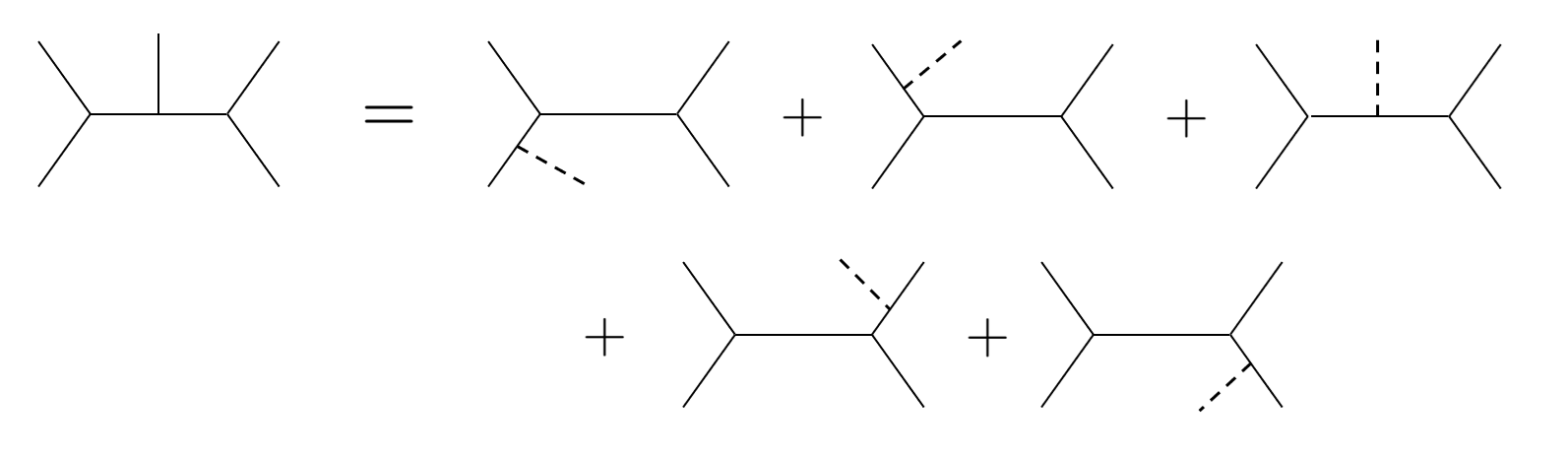} 
    \caption{ Illustration of the five-point case $n=5$, showing the five distinct cubic tree diagrams obtained by inserting an additional external leg along each edge of a fixed four-point cubic tree diagram. } \label{2n-5 sum}
\end{figure}

Let us now extend the analysis of the soft limit to the general $n$-graviton cubic decomposition \eqref{cubic decomposition}, with $n>4$. We first examine how the sum over distinct cubic tree diagrams, $g\in\Gamma_n^{(3)}$, behaves when one of the external legs becomes soft.  For an $n$-point amplitude,  the set $\Gamma_n^{(3)}$  contains $(2n-5)!!$ distinct cubic tree diagrams. Consequently, the ratio of the cardinalities of $\Gamma_n^{(3)}$ and $\Gamma_{n-1}^{(3)}$ is 
\begin{equation}
    |\Gamma_n^{(3)}|/|\Gamma_{n-1}^{(3)}|=2n-5.
\end{equation}
To understand this relation, consider removing a fixed external leg from an $n$-point cubic tree diagram. The cubic vertex to which this leg was attached becomes a degree-two vertex, which can be eliminated by joining its two remaining edges. This procedure produces an $(n-1)$-point cubic tree diagram, although several distinct $n$-point diagrams may reduce to the same diagram. Conversely, any $(n-1)$-point cubic tree diagram can generate exactly $2n-5$ distinct $n$-point diagrams by inserting the removed external leg, together with a new cubic vertex, along any of its $2n-5$ edges\footnote{Indeed, each $(n-1)$-point cubic tree diagram has $(n-1)$ external legs and $((n-1)-3)$ internal lines, giving a total of $2n-5$ edges.}, whether internal lines or external legs. This establishes the combinatorial relation between the two sets of cubic tree diagrams, allowing us to reorganize the sum over $n$-point diagrams as
\begin{equation}
    \sum_{g \in \Gamma_n^{(3)}}=\sum_{E=1}^{2n-5}\sum_{g' \in \Gamma_{n-1}^{(3)}},
\end{equation}
where $E=E(g')$ denotes the set of $2n-5$ edges of the diagram $g'\in \Gamma_{n-1}^{(3)}$, including both internal and external edges. An illustration for the $n=5$ case is provided in Fig. \ref{2n-5 sum}. We can further separate the contributions from external and internal edges,
\begin{equation}\label{int and ext sum}
    \sum_{E=1}^{2n-5}=\sum_{E_{\textrm{ext}}=1}^{n-1}+\sum_{E_{\textrm{int}}=1}^{n-4}.
\end{equation}
This distinction is particularly relevant in the soft limit, since insertions along external legs generate the singular contributions associated with Weinberg's leading soft graviton theorem, whereas insertions along internal lines contribute only at subleading order or beyond.

Let us now justify why the sum over internal lines does not contribute at leading order in the soft limit in \eqref{int and ext sum}. Consider a soft graviton with momentum $k_{\textrm{soft}}=\varepsilon \eta_{\textrm{soft}} q_{\textrm{soft}}$, where $\varepsilon\to0$. When the soft graviton is inserted along an external line carrying momentum $k_j$, the resulting diagram contains a propagator $1/(2 \varepsilon \eta_{\textrm{soft}}q_{\textrm{soft}}\cdot k_j)$
which exhibits the characteristic leading soft singularity $1/\varepsilon$.  In contrast, an insertion along an internal line carrying momentum $P$ introduces an additional propagator, giving 
\begin{equation}
    \frac{1}{P^2(k_{\textrm{soft}}+P)^2}\sim \frac{1}{(P^2)^2}+\mathcal{O}(\varepsilon).
\end{equation}
Thus, for generic kinematics with $P^2\neq0$, insertions along internal lines remain finite in the soft limit and cannot contribute to the leading $1/\varepsilon$ singularity. Thus, at leading order in the soft limit, contributions from insertions along internal lines are suppressed, and only those associated with insertions along external lines survive. Consequently, the sum over cubic diagrams effectively reduces to the contributions from insertions along external legs,
\begin{equation}\label{suma grafos a soft}
   \sum_{g\in\Gamma_n^{(3)}}
\longrightarrow
\sum_{E_{\mathrm{ext}}=1}^{n-1}\sum_{g'\in\Gamma_{n-1}^{(3)}}.
\end{equation}
The second step is to generalize the expansion of kinematic numerators introduced in  Eq. \eqref{N0 expand n=4}. For an arbitrary $n$-point cubic diagram $g$, we expand the corresponding numerator in powers of the soft energy $\varepsilon$,
\begin{equation}\label{Ng soft exp}
    N_{n, g}=\sum_{t=0}^{t_{\textrm{max}}}\varepsilon^t N_{n, g}^{(t)},
\end{equation}
where $t_{\textrm{max}}$ is determined by  the polynomial degree of $N_{n, g}$ in the soft momentum and may depend on the chosen cubic representation.

The third and final step is to examine the behavior of the propagators appearing in the cubic decomposition \eqref{cubic decomposition}. When a soft graviton is attached to an external hard leg $j$ of an $(n-1)$-point cubic diagram $g'$, a new internal propagator is introduced, carrying momentum $k_j+k_{\mathrm{soft}}$. Since both external momenta are on shell, the corresponding denominator becomes $(k_j+k_{\mathrm{soft}})^2=2\varepsilon\eta_{\mathrm{soft}}k_j\cdot q_{\mathrm{soft}}$, giving rise to the leading $1/\varepsilon$ singularity. In contrast, all remaining propagators approach those of the original $(n-1)$-point diagram $g'$ and remain finite for generic kinematics. Consequently, the leading soft divergence of the complete product of propagators originates entirely from the newly introduced internal line
\begin{equation}
    \frac{1}{\prod_{e \in g} P_{L_e}^2}=\frac{1}{2 \varepsilon \eta_{\textrm{soft}} k_j \cdot q_{\textrm{soft}}}\frac{1}{\prod_{e' \in g^{\prime}} P_{L_{e'}}^2}+\mathcal{O}(\varepsilon^0).
\end{equation}
Thus, the leading soft contribution of each external line insertion contains the expected singular propagator multiplied by the propagator structure of the reduced diagram $g'$.

Motivated by the explicit four-graviton result \eqref{soft de 4 a 3}, we organize the leading coefficient in the expansion \eqref{Ng soft exp}, for a diagram $g$ obtained by inserting the soft graviton along the external edge associated with the hard leg $j$, into a factorizing contribution and a remainder,
\begin{equation}\label{conjetura 1}
    Q_{n, g}=N_{n,g}^{(0)}-(\epsilon_{\textrm{soft}}\cdot k_j)^2 N_{n-1,g'}.
\end{equation}
Here, $Q_{n,g}$ denotes the remainder after subtracting the factorizing contribution from the leading numerator.  The decomposition \eqref{conjetura 1} is motivated by the expected soft behavior of the cubic vertex, as discussed below. Since cubic kinematic numerators are not uniquely defined, the remainder generally depends on the chosen cubic representation. For generic hard kinematics, Weinberg's leading soft theorem implies that the weighted sum of these remainders vanishes,
\begin{equation}\label{conjetura 2}
    \sum_{j\neq \textrm{soft}}\frac{1}{2 \eta_{\textrm{soft}} k_j \cdot q_{\textrm{soft}}}\sum_{g'\in\Gamma_{n-1}^{(3)}}
\frac{Q_{n,g}}{\prod_{e'\in g'}P_{L_{e'}}^{2}}=0.
\end{equation}
Here, the label $g\equiv g(j,g')$ denotes the $n$-point diagram obtained by inserting the soft graviton along the external line $j$ of $g'$.

The factorizing contribution introduced in \eqref{conjetura 1} can be motivated by examining the structure of the kinematic numerators in the soft limit. By construction, $N_{n,g}^{(0)}$ contains no explicit dependence on the soft momentum, although it may involve contractions of the soft polarization with hard momenta or polarizations, such as $(\epsilon_{\mathrm{soft}}\cdot k_j)$ and $(\epsilon_{\mathrm{soft}}\cdot\epsilon_{j})$. In particular,
\begin{equation}
    \mathcal{O}(\epsilon_{\textrm{soft}}\cdot k_{j} )=\mathcal{O}(\varepsilon^0).
\end{equation}
Consider the cubic vertex connecting the soft graviton to an external hard leg $j$, with the third line carrying momentum $P$. Momentum conservation at this vertex gives $
P+k_j+k_{\mathrm{soft}}=0.$ Using the transversality condition $\epsilon_j\cdot k_j=0$, we obtain
\begin{equation}  
\epsilon_j\cdot P
=-\epsilon_j\cdot k_{\mathrm{soft}}
=\mathcal O(\varepsilon).
\end{equation}
Together with the structure of the three-graviton amplitude \eqref{three graviton A}, this suggests a leading contribution to the cubic vertex of the form
\begin{equation}  
        V_{3}\sim (\epsilon_{\textrm{soft}}\cdot k_{j})^2(\epsilon_j\cdot \epsilon_{P})^2+\mathcal{O}(\varepsilon),
\end{equation}
where the expression indicates the factorizing contribution rather than necessarily the complete vertex.  After contraction with the remaining part of the diagram, the factor involving the hard and internal polarizations can contribute to the numerator $N_{n-1,g'}$.  This motivates the factorizing contribution in \eqref{conjetura 1}, while the remainder $Q_{n,g}$ accounts for contributions not captured by this argument.

Combining the leading behavior of the propagators with the numerator decomposition \eqref{conjetura 1}, and using the cancellation of the remainder contributions implied by Weinberg's leading soft theorem \eqref{conjetura 2}, we obtain
\begin{equation}\label{weinberg cubic}
\begin{aligned}
     M_n&=\frac{1}{\varepsilon}\left(\sum_{j\neq \textrm{soft}}^{n}\frac{(e_{\textrm{soft}}\cdot k_j)^2 }{2\eta_{\textrm{soft}} k_j \cdot q_{\textrm{soft}}}\right)\left(\sum_{g'\in\Gamma_{n-1}^{(3)}}\frac{N_{n-1,g'} }{\prod_{e'\in g'}P_{L_{e'}}^2}\right)+\mathcal{O}(\varepsilon^0),\\
     &=\frac{1}{\varepsilon}S^{(0)}M_{n-1}+\mathcal{O}(\varepsilon^0).
\end{aligned}  
\end{equation}
Equation \eqref{weinberg cubic} expresses Weinberg's leading soft graviton theorem within the cubic-graph decomposition. Under the assumptions of the preceding soft expansion, the cancellation condition \eqref{conjetura 2} is equivalent to the leading soft theorem. Consequently, this cancellation does not provide an independent constraint on individual cubic numerators, but rather expresses the consistency of their collective soft behavior with the universal gravitational soft factorization.

Finally, we can relate this structure to the coefficients $D_{g,\alpha}$ introduced in \eqref{N kinematic factor }. Recalling the expansion of the kinematic numerator in powers of the external energies, we have 
\begin{equation}
    N_{n, g}=\sum_{\alpha}D_{g, \alpha}(q, \epsilon)\,\varepsilon^{p_{\textrm{soft}}^{(\alpha)}}\left(\prod_{i\neq \textrm{soft}}^n\omega_i^{p_i^{(\alpha)}}\right)=\sum_{t\geq 0}\varepsilon^{t}N_{n,g}^{(t)}. 
\end{equation}
Hence, the coefficient at order $t$ is
\begin{eqnarray}
    N^{(t)}_{n, g}=\sum_{\alpha:\; p_{\text {soft }}^{(\alpha)}=t} D_{g, \alpha}(q, \epsilon)\prod_{i\neq \textrm{soft}}^n\omega_i^{p_i^{(\alpha)}}.
\end{eqnarray}
In particular, the leading coefficient is obtained by restricting the sum to terms with $p_{\mathrm{soft}}^{(\alpha)}=0$. Combining this result with the decomposition of the leading numerator \eqref{conjetura 1}, we find
\begin{eqnarray}\label{final conjeture}
     N_{n-1,g'}=\frac{1}{(\epsilon_{\textrm{soft}}\cdot k_{j})^2}\left(\sum_{\alpha:\; p_{\text {soft }}^{(\alpha)}=0} D_{g, \alpha}(q, \epsilon)\prod_{i\neq \textrm{soft}}^n\omega_i^{p_i^{(\alpha)}}\right)-\frac{Q_{n, g}}{(\epsilon_{\textrm{soft}}\cdot k_{j})^2}.
\end{eqnarray}
Here, $j=j(g)$ denotes the external hard leg to which the soft graviton is directly attached in the cubic tree diagram $g$. Equation \eqref{final conjeture} relates the coefficients of the external-energy expansion to the leading soft behavior of the cubic numerators. Since the remainder depends on the chosen cubic representation, this relation does not independently determine the individual numerators. If the remainder vanishes for a particular choice of cubic numerators, the relation reduces to a direct identification of $N_{n-1,g'}$ with the corresponding zero soft-energy coefficient.

\section{Power counting in MHV graviton amplitudes}\label{Power counting in MHV celestial graviton amplitude}

In this appendix, we derive the explicit dependence on the external energies of the product of the $\beta_j$ factors appearing in the MHV graviton amplitude \eqref{MHV Graviton 1}. Let us consider the product \eqref{beta factor}
\begin{eqnarray}\label{prodB1}
    \begin{aligned}
          \prod_{j=4}^{n-1}\beta_{j}=& \prod_{j=4}^{n-1}\left(\omega_{j}\frac{z_{j \,j+1}}{z_{2\, j+1} }\sum_{r=3}^{j-1}\eta_{r}\omega_{r}z_{2\, r}\bar{z}_{r j}\right),\\
          =& \prod_{j=4}^{n-1}\left(\omega_j\sum_{r=3}^{j-1}C_{j r} \omega_r\right)
    \end{aligned}
\end{eqnarray}
where we defined
\begin{eqnarray}\label{C coeff}
   C_{j r} =\eta_{r}z_{2\, r}\bar{z}_{r j}\frac{z_{j \,j+1}}{z_{2\, j+1} }.
\end{eqnarray}
To illustrate the structure of the product \eqref{prodB1}, let us consider the case with $n=6$, namely
\begin{equation}\label{examples n=6}
\begin{aligned}
    \prod_{j=4}^{5}\beta_{j}=C_{43}  C_{53}\omega_3^2 \omega_4 \omega_5  +C_{43} C_{54}\omega_3 \omega_4^2 \omega_5.
\end{aligned}
\end{equation}
This example makes the general structure of the product transparent. For an arbitrary $n$, its dependence on the external energies can be organized into a finite sum of monomials with definite powers. The aim of the following construction is therefore to systematize the expansion of the product in terms of such monomials. It follows from the product \eqref{beta factor} that
\begin{eqnarray}\label{prodB2}
    \begin{aligned}
          \prod_{j=4}^{n-1}\beta_{j}=&\left(\prod_{j=4}^{n-1}\omega_j\right)\left(\sum_{r_4=3}^{3}C_{4 r_4} \omega_{r_4}\right)\left(\sum_{r_5=3}^{4}C_{5 r_5} \omega_{r_5}\right)\cdots \left(\sum_{r_{n-1}=3}^{n-2}C_{n-1 r_{n-1}} \omega_{r_{n-1}}\right),\\
          =&\left(\prod_{j=4}^{n-1}\omega_j\right)\left(\sum_{r_4=3}^{3}\cdots \sum_{r_{n-1}=3}^{n-2} \prod_{k=4}^{n-1} C_{k r_{k}}\omega_{r_{k}}\right),
    \end{aligned}
\end{eqnarray}
where we successively applied the property $\left(\sum_{r_i}A_{r_i}\right)\left(\sum_{r_j}B_{r_j}\right)=\sum_{r_i}\sum_{r_j}A_{r_i} B_{r_j}$ to all factors. We now combine all contributions of the external energies $\omega_i$ into a single power.  We note that in the product $\prod_j \omega_j$, with $j=4, 5, \dots, n-1,$ each energy appears just once, such that it is convenient to write
\begin{equation}
         \prod_{i=4}^{n-1}\omega_i=\prod_{j=3}^{n-1}\omega_j^{\sum_{i=4}^{n-1}\delta_{i j }}.
\end{equation}
The same reasoning can be applied to the factors $\omega_{r_k}$. The indices $r_k$ are summed independently and may take the same value for different $k$. Consequently, the same external energy can appear several times in the product,  thereby increasing its power in the corresponding monomial. This multiplicity is conveniently encoded by the Kronecker-delta sum $\sum_{k=4}^{n-1}\delta_{r_k j},$ which counts the number of indices $r_k$ that are equal to a fixed value $j$. Then
\begin{equation}
    \sum_{r_4=3}^{3}\cdots \sum_{r_{n-1}=3}^{n-2} \left(\prod_{k=4}^{n-1} C_{k r_{k}}\omega_{r_{k}}\right)=\sum_{r_4=3}^{3}\cdots \sum_{r_{n-1}=3}^{n-2} \left(\prod_{k=4}^{n-1} C_{k r_{k}}\right)\prod_{j=3}^{n-1}\omega_{j}^{\sum_{k=4}^{n-1}\delta_{r_k j}}.
\end{equation}
For a given choice $R:= (r_4, r_5, \dots, r_{n-1})$, it is therefore natural to collect all occurrences of each energy $\omega_j$ into a single exponent $p_j(R)$, which counts its total multiplicity in that monomial
\begin{eqnarray}\label{prodB3}
          \prod_{j=4}^{n-1}\beta_{j}=\sum_{r_4=3}^{3}\cdots \sum_{r_{n-1}=3}^{n-2} \left(\prod_{k=4}^{n-1} C_{k r_{k}}\right)\left(\prod_{j=3}^{n-1}\omega_{j}^{p_{j}(R)}\right),
\end{eqnarray}
where
\begin{equation}\label{p(R)}
    p_{j}(R)=\sum_{k=4}^{n-1}\left(\delta_{k j }+\delta_{r_k j}\right).
\end{equation}
We note that 
\begin{eqnarray}\label{sum p(R)}
    \sum_{j=3}^{n-1} p_j(R)=2(n-4),
\end{eqnarray}
as expected by virtue of the homogeneity of graviton amplitudes. This result is independent of the choice of $R$.

Let us check this construction \eqref{prodB3} explicitly in the case $n=6$. According to the ranges of the sums, there are only two possible choices for $R$, $(r_4=3,\, r_5=3)$ and $(r_4=3,\, r_5=4)$. Therefore,
\begin{equation}
    \begin{aligned}
         \prod_{j=4}^{5}\beta_{j}=& \sum_{r_4=3}^3 \sum_{r_5=3}^4  \left(\prod_{j=4}^{5} C_{j r_j}\right)\prod_{k=3}^{5}\omega_k^{p_k(R)},\\
         =& \sum_{r_4=3}^3 \sum_{r_5=3}^4   C_{4 r_4} C_{5 r_5}\,\omega_3^{p_3(R)} \omega_4^{p_4(R)} \omega_5^{p_5(R)},\\
         =&C_{43}  C_{53}\omega_3^2 \omega_4 \omega_5  +C_{43} C_{54}\omega_3 \omega_4^2 \omega_5,
    \end{aligned}
\end{equation}
in agreement with \eqref{examples n=6}, where we used that $ (p_3(R_1),  p_4(R_1), p_5(R_1))=(2, 1, 1)$ together with
$(p_3(R_2),  p_4(R_2), p_5(R_2))=(1, 2, 1)$.

Let $\mathcal{R}_n$ denote the set of all possible choices of $R$ for a given $n$. Thus, for $4<n\leq 8$, the corresponding sets $\mathcal{R}_n$ can be constructed explicitly and listed case by case
\begin{equation}
\begin{array}{|c|c|c|}
\hline
n & \mathcal{R}_n & |\mathcal{R}_n|\\
\hline
5 & \{3\} & 1!=1 \\
\hline
6 & \{(3,3),(3,4)\} & 2!=2 \\
\hline
7 &
\{(3,3,3),(3,3,4),(3,3,5),
(3,4,3),(3,4,4),(3,4,5)\}
& 3!=6 \\
\hline
8 &
\begin{gathered}
\{
(3,3,3,3),(3,3,3,4),(3,3,3,5),(3,3,3,6),\\
(3,3,4,3),(3,3,4,4),(3,3,4,5),(3,3,4,6),\\
(3,3,5,3),(3,3,5,4),(3,3,5,5),(3,3,5,6),\\
(3,4,3,3),(3,4,3,4),(3,4,3,5),(3,4,3,6),\\
(3,4,4,3),(3,4,4,4),(3,4,4,5),(3,4,4,6),\\
(3,4,5,3),(3,4,5,4),(3,4,5,5),(3,4,5,6)
\}
\end{gathered}
& 4!=24 \\
\hline
\end{array}
\end{equation}
Since each index $r_j$ can take $(j-3)$ different values, the total number of admissible choices for $R$, at fixed $n$, is
\begin{eqnarray}
    |\mathcal{R}_n|&=&\prod_{j=4}^{n-1}(j-3)=(n-4)!.
\end{eqnarray}
Meanwhile, the corresponding exponents $p_k(R)$ for $n\leq 7$ are given by
\begin{equation}
\begin{aligned}
n=5:&\quad
\begin{array}{|c|c|c|}
\hline
R & \left(p_3,p_4\right) & \text{monomial}\\
\hline
(3) & (1,1) & \omega_3\omega_4\\
\hline
\end{array}\,,
\\[2mm]
n=6:&\quad
\begin{array}{|c|c|c|}
\hline
R & \left(p_3,p_4,p_5\right) & \text{monomial}\\
\hline
(3,3) & (2,1,1) & \omega_3^2\omega_4\omega_5\\
(3,4) & (1,2,1) & \omega_3\omega_4^2\omega_5\\
\hline
\end{array}\,,
\\[2mm]
n=7:&\quad
\begin{array}{|c|c|c|}
\hline
R & \left(p_3,p_4,p_5,p_6\right) & \text{monomial}\\
\hline
(3,3,3) & (3,1,1,1) & \omega_3^3\omega_4\omega_5\omega_6\\
(3,3,4) & (2,2,1,1) & \omega_3^2\omega_4^2\omega_5\omega_6\\
(3,3,5) & (2,1,2,1) & \omega_3^2\omega_4\omega_5^2\omega_6\\
(3,4,3) & (2,2,1,1) & \omega_3^2\omega_4^2\omega_5\omega_6\\
(3,4,4) & (1,3,1,1) & \omega_3\omega_4^3\omega_5\omega_6\\
(3,4,5) & (1,2,2,1) & \omega_3\omega_4^2\omega_5^2\omega_6\\
\hline
\end{array}\,.
\end{aligned}
\end{equation}

The transformation to simplex coordinates of \eqref{prodB3} can be carried out straightforwardly, such that
\begin{eqnarray}\label{prodB simplex} \prod_{j=4}^{n-1}\beta_{j}=\omega^{2(n-4)}\sum_{r_4=3}^{3}\cdots \sum_{r_{n-1}=3}^{n-2} \left(\prod_{k=4}^{n-1} C_{k r_{k}}\right)\left(\prod_{j=3}^{n-1}y_{j}^{p_{j}(R)}\right), 
\end{eqnarray}
where Eq. \eqref{sum p(R)} was used.

\section{Dirichlet distributions}\label{Dirichlet distributions}

The Dirichlet distribution \cite{doi:https://doi.org/10.1002/0471722065.ch49, doi.org/10.1002/9781118445112} is a continuous probability distribution defined on the simplex $y_i\geq 0$, with $\sum_i y_i=1$. Its density is proportional to $\prod_i y_i^{\alpha_i-1}$, with normalization given by the multivariate beta function. In the present context, the simplex integrals appearing in the Mellin representation have precisely this Dirichlet structure, while additional monomial factors shift the corresponding parameters. This provides a useful interpretation of the resulting confluent Lauricella functions as exponential moments of Dirichlet-type measures.

The starting point is the multivariate beta function integral \eqref{integral beta simplex}, which provides a natural motivation for introducing the Dirichlet measure,
\begin{equation}\label{Dirichlet measure}
    d\mu_{\textrm{D}}(y)=\prod_{k=1}
^n dy_k \prod_{j=1}^{n} y_j^{b_j-1}  \delta\left(1-\sum^{n}_{k}y_k\right) \frac{\Gamma\left(c\right)}{\prod_{k=1}^{n}\Gamma(b_k)}, \qquad \int  d\mu_{\textrm{D}}(y)=1.
\end{equation}
On the other hand, from \eqref{MHV celestial 4} and the preceding steps, we can read off
\begin{equation}
   \frac{\Gamma\left(c\right)}{\prod_{k=1}^{n}\Gamma(b_k)} \int_{0}^\infty  \prod_{j=1}
^n dy_k \prod_{j=1}^{n} y_j^{b_j-1}  \delta\left(1-\sum^{n}_{k}y_k\right)e^{i \sum_k y_k \xi_k}=\Phi_2^{(n)}\left(\textbf{b}; c; \textbf{x}\right),
\end{equation}
with $x_k=i\xi_k$ and $c=\sum_k b_k$. Therefore, the multivariate confluent Lauricella
hypergeometric function can be expressed as the expectation value of an exponential factor under the Dirichlet distribution
\begin{equation}\label{Lauricella Dirichlet}
    \begin{aligned}
        \Phi_2^{(n)}\left(\textbf{b} ; c ; \textbf{x}\right)=&\int  d\mu_{\textrm{D}}(y) \,e^{i\sum_k y_k \xi_k}\equiv \langle e^{i\sum_k y_k \xi_k} \rangle_{\textrm{D}},\\
        =&\sum_{m_1, \dots, m_n=0}^{\infty}\prod_{j=1}^n \frac{(i\xi_j)^{m_j}}{m_j !}\left\langle \prod_{j=1}^n y_{j}^{m_j}\right\rangle_{\textrm{D}},
    \end{aligned}
\end{equation}
where the second line follows from the Taylor expansion of the exponential, and the expectation values are the moments of the Dirichlet distribution. Thus, the Lauricella series is generated by the mixed moments of the Dirichlet distribution through the expansion of the exponential factor 
\begin{equation}
    \left\langle \prod_{j=1}^n y_{j}^{m_j}\right\rangle_{\textrm{D}}=\frac{\left(b_1\right)_{m_1} \cdots\left(b_n\right)_{m_n}}{(c)_{m_1+\cdots+m_n}}.
\end{equation}

\section{Klein space}\label{The Klein space}

In Minkowski spacetime with Lorentzian signature $\mathbb{R}^{1, 3}$, future and past null infinity ($\mathcal{I}=\mathcal{I}^+ \cup \mathcal{I}^-$) are locally described as the product of a null direction and a two-sphere, the celestial sphere. Massless particles are naturally associated with points on this celestial sphere. Their momenta are parametrized by an energy scale and by complex coordinates $(z, \bar{z})$ on the celestial sphere, where $\bar{z}$ is the complex conjugate of $z$. The Lorentz group is locally isomorphic to $SL(2; \mathbb{C})$, which acts on the celestial sphere as global conformal transformations. By contrast, in Klein space $\mathbb{R}^{2,2}$, the metric contains two timelike and two spacelike directions,  and the Lorentz group is locally isomorphic to $SL(2,\mathbb{R})_\textrm{L}\times SL(2,\mathbb{R})_\textrm{R}.$
As a consequence, the two new celestial coordinates are no longer complex conjugates, but independent real variables. This makes the left- and right-moving conformal structures manifest and provides a natural real setting for spinor-helicity variables and celestial amplitudes. In Klein space, null infinity consists of a single connected component, the product of a null direction and a torus, the celestial torus (Lorentzian torus). Let us review the Klein geometry \cite{Melton:2023bjw, Atanasov:2021oyu, Bhattacharjee:2021mdc}.

The line element for Klein space $\mathbb{R}^{2, 2}$ is
\begin{eqnarray}
    ds^2=-\left(d X^0\right)^2-\left(d X^1\right)^2+\left(d X^2\right)^2+\left(d X^3\right)^2.
\end{eqnarray}
The light cone from the origin is removed in order to define the $AdS_3$ foliation of both the spacelike ($W^s:\;X^2>0$) and timelike ($W^t:\;X^2<0$) regions of Klein space. The foliation is based on the following decomposition 
\begin{equation}
    \begin{aligned}
        W^s:& \quad X^\mu=\tau \widehat{x}_{-}^\mu, \quad \widehat{x}_{-}^2=+1,\\
    W^t:& \quad X^\mu=\tau \widehat{x}_{+}^\mu, \quad \widehat{x}_{+}^2=-1,
    \end{aligned}   
\end{equation}
where $\tau=\sqrt{|X^2|}\in (0, \infty)$.  The surfaces at constant $\tau$, the leaves, are locally $AdS_3/\mathbb{Z}$. On the null cone ($X^2=0$), the coordinate $\tau$ vanishes and $\widehat{x}^\mu$ is not well defined. Using global $AdS_3$ coordinates
\begin{equation}\label{embeding 1}
    \begin{aligned}
         W^s:& \quad  \widehat{x}_{-}^\mu=(\sinh \rho \cos \psi, \sinh \rho \sin \psi, \cosh \rho \cos \varphi, \cosh \rho \sin \varphi),\\
       W^t:& \quad \widehat{x}_{+}^\mu=(\cosh \rho \cos \psi, \cosh \rho \sin \psi, \sinh \rho \cos \varphi, \sinh \rho \sin \varphi),
    \end{aligned}
\end{equation}
with $\rho\in(0, \infty)$ and $\psi\sim\psi+2\pi$, $\varphi\sim\varphi+2\pi$ cyclic coordinates.  In each region, the line elements are 
\begin{equation}\label{globalAdS}
     \begin{aligned}
         W^s:&d s^2_-=d \tau^2-\tau^2\left(-\cosh ^2\rho \,d\varphi^2+\sinh ^2\rho\, d\psi^2+d \rho^2\right),\\ 
         W^t:& d s^2_+=-d \tau^2+\tau^2\left(-\cosh^2 \rho\, d\psi^2+\sinh ^2\rho\, d\varphi^2+d \rho^2\right).
     \end{aligned}    
\end{equation}
At constant $\tau,$ the conformal boundary is located at $\rho\to\infty$. Up to the divergent conformal factor $e^{2\rho}/4$, the induced boundary metric becomes
\begin{equation}
    \begin{aligned}
     W^s:&\left.d s^2_-\right|_{\tau=\textrm{cte},\; \rho\to\infty}=d\varphi^2-d\psi^2,\\
      W^t:& \left.d s^2_+\right|_{\tau=\textrm{cte},\; \rho\to\infty}=-d\psi^2+ d\varphi^2.
    \end{aligned}     
\end{equation}
Thus, the conformal boundary of each leaf is indeed a Lorentzian torus, the celestial torus $\mathcal{CT}^2=S^1 \times S^1$. In contrast to the celestial sphere, the celestial torus allows for a real parametrization of the conformal metric. For instance, for the timelike wedge, one may introduce the null coordinates $\sigma=\frac{\psi+\varphi}{2}, \quad \bar{\sigma}=\frac{\psi-\varphi}{2}$, and then the real planar coordinates $
z=\tan \sigma, \quad \bar{z}=\tan \bar{\sigma}$, such that
\begin{equation}
    \left.d s^2_+\right|_{t=\textrm{cte},\; \rho\to\infty}=-4 d\sigma d\bar{\sigma}=-\frac{4 dz d\bar{z}}{(1+z^2)(1+\bar{z}^2)}. 
\end{equation}
Then, as announced above, the global conformal group on the celestial torus naturally acts via $SL(2; \mathbb{R})\times SL(2; \mathbb{R}).$

Having identified the conformal boundary with the celestial torus, we now use this boundary geometry to parametrize the asymptotic data of massless scattering.  More precisely, points on $\mathcal{CT}^2$ label real null directions in Klein space, and hence provide the natural celestial coordinates for the external momenta. Let $k_i^\mu=\eta_i\omega_i q_i^\mu$, where
\begin{equation}
     q_i^\mu=\frac{1}{2}(1-z_i\bar{z}_i, z_i+\bar{z}_i, 1+z_i\bar{z}_i, z_i-\bar{z}_i),
\end{equation}
where $ q_i^2=-(q_i^0)^2-(q_i^1)^2+(q_i^2)^2+(q_i^3)^2=0$ and $(z, \bar{z})\in\mathbb{R}^2$. Returning to global coordinates, one can define $k_i^\mu= \eta_i\omega_i \widehat{q}^{\mu}_{i}(2\cos\sigma_i \cos\bar{\sigma}_i)^{-1}$ with 
\begin{equation}\label{momentum torus parametrization}
     \widehat{q}_i^{\mu}=(\cos\psi_i,\,\sin\psi_i,\,\cos\varphi_i,\,\sin\varphi_i),
\end{equation}
which are null vectors parametrized by points on the celestial torus. The transformation of celestial amplitudes to global coordinates in Klein space is achieved by inserting the global parameterization into the definition, followed by an appropriate rescaling of the energy variables, $\omega_i \mapsto \left(2\cos \sigma_i \cos \bar{\sigma}_i\right) \omega_i$, such that all the dependence on the factor $\left(2\cos \sigma_i \cos \bar{\sigma}_i\right)$ is factored out. For instance, see Eq. (2.22) of \cite{Melton:2023bjw}.

Finally, for a vector parametrized in global coordinates \eqref{embeding 1}, it follows that 
\begin{equation}\label{q cdot x klein}
    \begin{aligned}
        \widehat{q}_i\cdot \widehat{x}_+=&  \cos \left(\varphi-\varphi_i\right) \sinh \rho-\cos \left(\psi-\psi_i\right) \cosh \rho,\\
     \widehat{q}_i\cdot \widehat{x}_-=&\cos \left(\varphi-\varphi_i\right) \cosh \rho-\cos \left(\psi-\psi_i\right) \sinh \rho.
    \end{aligned}
\end{equation}
Moreover,
\begin{equation}
     \widehat{q}_i\cdot \widehat{q}_j=\cos \varphi_{i j}-\cos \psi_{i j}=2 \Sigma_{ij} \bar{\Sigma}_{ij},
\end{equation}
with $\Sigma_{ij}=\sin\sigma_{ij},\,\bar{\Sigma}_{ij}=\sin\bar{\sigma}_{ij}$, the separation on the celestial torus.
In global coordinates, the map $\bar{z}_i\to -\bar{z}_i$ corresponds to $\psi_i \leftrightarrow \varphi_i$. Introducing one final change of variables $(\psi, \varphi) \rightarrow(\varphi+\pi, \psi+\pi) ,$ it is straightforward to see from \eqref{q cdot x klein} 
\begin{eqnarray}\label{barz to -barz}
    \widehat{q}_i\left(z_i, \bar{z}_i\right) \cdot \widehat{x}_{+}=\widehat{q}_i\left(z_i,-\bar{z}_i\right) \cdot \widehat{x}_{-} .
\end{eqnarray}

\section{Witten contact diagrams and Liouville correlators}\label{Witten contact diagrams and Liouville correlators}

In this section, we show that the bulk-to-boundary propagator \eqref{Propagator K}, which appears in the celestial MHV graviton amplitude \eqref{Mellin MHV Witten}, indeed takes the standard form. Finally, we review Appendix A of \cite{Melton:2024akx} in reverse, starting from the final expression and tracing the steps back to connect it with Liouville correlators. The starting point is to express the contact Witten diagram in \eqref{Mellin MHV Witten} in $AdS$ global coordinates \eqref{globalAdS}. In particular, performing an analytic continuation of the form $\psi=it$, together with $\psi_k =it_k$, such that for the timelike region \eqref{q cdot x klein}
\begin{equation}     
 \widehat{q}_k \cdot \widehat{x}_{+} =-\left[\cosh \rho \cosh \left(t-t_k\right)-\sinh \rho \cos \left(\varphi-\varphi_k\right)\right],
\end{equation}
where we used $\cos(ix)=\cosh(x).$ We introduce a set of complex Poincaré coordinates on $H^3$, $(u, y, \bar{y})$, through
\begin{equation}
     u=e^t\sech \rho, \quad y=e^{t+i \varphi} \tanh \rho, \quad \bar{y}=e^{t-i \varphi} \tanh \rho.
\end{equation}
In the above set of coordinates, the (timelike) line element \eqref{globalAdS} reads
\begin{equation}
     ds_{H^3}^2=\frac{d u^2+d y d \bar{y}}{u^2}.
\end{equation}
The conformal boundary is located at $u\to 0$ (or $\rho\to\infty$). Therefore, reference points at the boundary are parametrized by
\begin{equation}
     z_k=e^{t_k+i \varphi_k}, \quad \bar{z}_k=e^{t_k-i \varphi_k}.
\end{equation}
With some effort, it can be shown that the following useful identity holds
\begin{equation}
     \widehat{q}_k \cdot \widehat{x}_{+} =-\frac{1}{2\sqrt{z_k\bar{z}_k}}\frac{u^2+\left(y-z_k\right)\left(\bar{y}-\bar{z}_k\right)}{u},
\end{equation}
where we used $2u\sqrt{z_k\bar{z}_k}=\frac{2e^{t+t_k}}{\cosh\rho}$. Since the $ \widehat{q}_i$ are null vectors defined projectively, $\widehat{q}_i\sim \lambda_i \widehat{q}_i$, we choose a normalization that absorbs the factor $2\sqrt{z_i\bar z_i}$. Therefore, the contact Witten diagram in \eqref{Mellin MHV Witten} and \eqref{Propagator K} can be written as
\begin{equation}
    \int\limits_{AdS_3/\mathbb{Z}} d^3\widehat{x}\prod_{k=1}^n \frac{1}{\left( -i\eta_k\widehat{x}\cdot \widehat{q}_k\right)^{\gamma_k}}=\left(\prod_{k=1}^n(i \eta_k)^{-\gamma_k}\right) \int\limits_{H^3} \frac{d u\,d y\,d \bar{y}}{u^3}\prod_{k=1}^n\left[\frac{u}{u^2+|y-z_k|^2}\right]^{\gamma_k}.
\end{equation}
Let us make the connection with Liouville correlators (Appendix A of \cite{Melton:2024akx}). Let $g\in SL(2; \mathbb{C})$ 
\begin{eqnarray}
    g=\begin{pmatrix}
        \alpha&&\beta\\
        \gamma&&\delta
    \end{pmatrix},\qquad\alpha, \beta, \gamma, \delta\in\mathbb{C},
\end{eqnarray}
with $\alpha\delta-\beta\gamma=1$. Let us also  consider a complex two-component spinor $\lambda_k=(z_k\; 1)$. It follows that
\begin{equation}
    \frac{1}{|g\lambda_k|^2}=\frac{1}{|\alpha z_k+\beta|^2 + |\gamma z_k+\delta|^2 }.
\end{equation}
On the other hand, the Iwasawa decomposition \cite{Freidel:2010xna} states that any matrix $g\in SL(2; \mathbb{C})$ can be uniquely written as 
\begin{equation}
    g=k\begin{pmatrix}
        u^{-1 / 2} & 0 \\
0 & u^{1 / 2}
    \end{pmatrix}
\begin{pmatrix}
    1 & -y \\
0 & 1
\end{pmatrix}, \quad k \in \mathrm{SU}(2),
\end{equation}
where $u\in(0, \infty)$ and $y\in\mathbb{C}$ are coordinates on $H^3=SL(2; \mathbb{C})/SU(2).$ With this parametrization, it follows that
\begin{equation}
     \frac{1}{|g\lambda_k|^2}=\frac{u}{u^2+|y-z_k|^2}.
\end{equation}
Therefore, the Witten contact diagram can be expressed as an integral on the $SL(2; \mathbb{C})$ group since
\begin{equation}\label{SL2C integral}
    \int\limits_{\mathrm{SL}(2, \mathbb{C})} d g \prod_{k=1}^n \frac{1}{\left(|g\lambda_k|^2\right)^{\gamma_k}}=2 \pi^2 \int\limits_{H^3} \frac{d u\,d y \,d \bar{y}}{u^3} \prod_{k=1}^n\left(\frac{u}{u^2+\left|y-z_k\right|^2}\right)^{\gamma_k},
\end{equation}
where the factor $2\pi^2$ comes from the integral over the $SU(2)$ subgroup, since $|g\lambda_k|^2$ is $SU(2)$ invariant, and
\begin{eqnarray}
    dg=dk\frac{du\,dy\,d\bar{y}}{u^3}.
\end{eqnarray}

Following Appendix A of \cite{Melton:2024akx}, the semiclassical all-light Liouville correlator is obtained by summing over the relevant complex classical saddles. After performing this sum and absorbing the resulting prefactors into $\mathcal{N}_b$, the correlator can be expressed as an integral over the $SL(2,\mathbb C)$ moduli 
\begin{equation}\label{liouville correlator 1}
    \left\langle\prod_j V_{b \sigma_j}\left(z_j, \bar{z}_j\right)\right\rangle=\mathcal{N}_b\int\limits_{\mathrm{SL}(2, \mathbb{C})} d g \prod_{j=1}^n \frac{1}{\left(|g\lambda_j|^2\right)^{2\sigma_j}},
\end{equation}
where $2\sigma_j=\gamma_j$ and
\begin{equation}\label{N def}
    \mathcal{N}_b=\frac{\mathrm{e}^{-2 \gamma_E+2 / b^2} \Lambda^{1 / b^2}}{\pi b^3} \csc \left(\pi\left(b^{-2}-\frac{1}{2} \mathcal{B}\right)\right) \Lambda^{-1-\frac{\mathcal{B}}{2}},
\end{equation}
where $\gamma_{E}$ is the Euler-Mascheroni constant and  $\mathcal{B}=2\left(\sum_j \sigma_j-2\right)\overset{\delta}{=}0$. The action of Liouville theory in the semiclassical limit $b\to 0$, in a coordinate patch of the $2-$sphere where the fiducial metric is taken to be flat, can be written as
\begin{equation}
    S_L=\frac{1}{4 \pi b^2} \int d^2 z\left(\partial \phi \bar{\partial} \phi+16 \Lambda \mathrm{e}^{\phi}\right)+\cdots
\end{equation}
where $\Lambda=\pi\mu b^2$ is held fixed in the semiclassical limit and where the ellipsis stands for boundary terms that we have neglected. The vertex operators take the form
\begin{equation}
    V_\alpha(z, \bar{z})=\mathrm{e}^{\alpha \phi(z, \bar{z}) / b}.
\end{equation}
In the semiclassical limit, light operators, $\alpha=b\sigma$, do not change the classical saddle
point. For an all-light correlation function with weights $\alpha_j=b\sigma_j$, the formula \eqref{liouville correlator 1} is recovered. Therefore,
\begin{equation}\label{Witten-Liouville}
    \int\limits_{AdS_3/\mathbb{Z}} d^3\widehat{x}\prod_{k=1}^n \frac{1}{\left( -i\eta_k\widehat{x}\cdot \widehat{q}_k\right)^{\gamma_k}}= \frac{\mathcal{N}^{-1}_b}{2\pi^2}  \left(\prod_{k=1}^n \eta_k^{-\gamma_k}\right)\left\langle\prod_{j=1}^n V_{b \gamma_j/2}\left(z_j, \bar{z}_j\right)\right\rangle.
\end{equation}
where we have used the identity $\prod_{k=1}^n i^{-\gamma_k}=1.$

\bibliography{refs}
\bibliographystyle{utphys}

\end{document}